\documentclass[lettersize,journal]{IEEEtran}
\usepackage{cite}
\usepackage{amsmath,amssymb,amsfonts}
\usepackage{graphicx}
\usepackage{textcomp}
\newcommand{\E}{\mathbb{E}}
\newcommand{\Prob}{\mathbb{P}}
\newcommand{\R}{\mathbb{R}}
\newcommand{\CN}{\mathcal{CN}}
\newcommand{\cC}{\mathcal{C}}
\newcommand{\cP}{\mathcal{P}}
\newcommand{\cB}{\mathcal{B}}
\newcommand{\cA}{\mathcal{A}}
\newcommand{\cE}{\mathcal{E}}
\newcommand{\tr}{\operatorname{tr}}
\newcommand{\vh}{\mathbf{h}}
\newcommand{\vhh}{\hat{\mathbf{h}}}
\newcommand{\vht}{\tilde{\mathbf{h}}}
\newcommand{\vz}{\mathbf{z}}
\newcommand{\vn}{\mathbf{n}}
\newcommand{\vy}{\mathbf{y}}
\newcommand{\mR}{\mathbf{R}}
\newcommand{\mI}{\mathbf{I}}

\newtheorem{theorem}{Theorem}
\newtheorem{lemma}{Lemma}

\newcommand{\kg}[1]{\kappa_{g,#1}}
\newcommand{\thg}[1]{\theta_{g,#1}}
\newcommand{\Gam}{\mathrm{Gamma}}
\newcommand{\mpc}[2]{\mu^{\mathrm{pc}}_{#1,#2}}
\def\BibTeX{{\rm B\kern-.05em{\sc i\kern-.025em b}\kern-.08em
		T\kern-.1667em\lower.7ex\hbox{E}\kern-.125emX}}

\begin{document}

\title{Pilot Contamination and SIC Order Inversion in Uplink NOMA Cell-Free Massive MIMO Networks}

\author{ Quoc Bao Bo, Duc Tan Tran, Trong Minh Hoang,~\IEEEmembership{Senior Member,~IEEE,}, Sinh Cong Lam*
\thanks{Quoc Bao Bo is with the Faculty of Electronics Engineering, School of Electrical and Electronic Engineering, Hanoi University of Industry, Hanoi, Vietnam (e-mail: baobq@haui.edu.vn).}
\thanks{Duc Tan Tran is with the Faculty of Electrical and Electronic Engineering, Phenikaa University, Hanoi, Vietnam (e-mail: tan.tranduc@phenikaa-uni.edu.vn).}
\thanks{Trong Minh Hoang is with the Faculty of Telecommunications 1, Posts and Telecommunications Institute of Technology, Hanoi, Vietnam	(emails: hoangtrongminh@ptit.edu.vn).}
\thanks{Sinh Cong Lam is with the Faculty of Electronics and Telecommunications, VNU University of Engineering and	Technology, Hanoi, Vietnam (email: congls@vnu.edu.vn)}
\thanks{Corresponding author: congls@vnu.edu.vn}}

\markboth{Journal of \LaTeX\ Class Files,~Vol.~14, No.~8, August~2021}%
{Shell \MakeLowercase{\textit{et al.}}: A Sample Article Using IEEEtran.cls for IEEE Journals}

\IEEEpubid{0000--0000/00\$00.00~\copyright~2021 IEEE}

\maketitle

\begin{abstract}
In power-domain non-orthogonal multiple access (NOMA), successive interference cancellation (SIC) relies on identifying the stronger user, yet in cell-free massive multiple-input multiple-output (MIMO) networks the statistic used for this decision is built from pilot-contaminated channel estimates. This paper develops a contamination-conditional stochastic-geometry framework for the uplink of a user-centric cell-free massive MIMO network in which two co-located users share a serving cluster. Conditioned on the co-pilot interference seen by each user, the composite estimated-channel gains are approximated by Gamma distributions whose parameters depend on the contamination level. Based on this model, we derive a semi-closed-form approximation of the probability that the SIC order is inverted and show that it decreases with the access point (AP) density toward a nonzero floor determined by the co-pilot users. On the same link state, we obtain the coverage probability of both users under order-adaptive and order-oblivious SIC, and the meta distribution of the signal-to-interference-plus-noise ratio (SINR). Monte Carlo simulations validate the analysis which show that order-adaptive SIC raises the coverage of the weak user by up to 8.8 percentage points and the effective pair throughput by up to 10.8\%, while preserving the coverage of the strong user.
\end{abstract}


\section{Introduction}
\label{sec:introduction}
Cell-free massive multiple-input multiple-output (MIMO) is a promising architecture for sixth-generation (6G) systems. In a cell-free network, distributed access points (APs) are connected to a central processing unit (CPU) to serve users coherently as a single boundaryless cell. To keep interference manageable while remaining scalable, the user-centric variant serves each user from a subset of nearby APs \cite{clustersurvey}. Since the number of orthogonal pilot sequences is limited by the coherence block, pilots must be reused across users. Thus, pilot contamination occurs and directly degrades the accuracy of channel estimation. To reduce pilot contamination, pilot assignment schemes based on interference awareness \cite{Singh2023}, spectral clustering \cite{Zhang2024pilot} and many-to-many matching \cite{Gao2024pilot} have been proposed. However, in spatially random deployments with a finite pilot length, these methods remain insufficient to completely eliminate contamination.

Non-orthogonal multiple access (NOMA) can be integrated into this architecture by superimposing users in the power domain and separating their signals through successive interference cancellation (SIC). This approach allows several users to share the same time-frequency resource, which raises the number of users served per coherence block. An early study of this combination \cite{LiBaduge2018} showed that intra-cluster pilot contamination and SIC error propagation can reduce the achievable sum rate of NOMA below that of orthogonal access. The analysis was later extended to general linear precoders with pilot-based channel estimation in \cite{Rezaei2020} and to adaptive switching between NOMA and orthogonal multiple access (OMA) with intra-cluster pilot reuse in \cite{Bashar2020}. In grant-free uplink scenarios, reconfigurable intelligent surface-aided cell-free massive MIMO-NOMA systems have also been studied with dynamic SIC reordering \cite{Ousseily2025}.

A separate line of work addresses the decoding order itself. For single-cell uplink NOMA, dynamic-ordered SIC driven by the instantaneous estimated power was analyzed in \cite{Gao2017}, and \cite{Gao2018} quantified how channel estimation errors corrupt both the decoding process and the order decision. The worst case of a fully inverted order was characterized in \cite{Ozduran2024}, whereas \cite{Xia2018} studied a receiver that continues the chain past an unsuccessful stage. Under finite blocklength and imperfect channel state information (CSI), \cite{Schiessl2020} showed that the ordering penalty grows for NOMA relative to orthogonal access. These works consider a single receiver and a fixed set of users, so the ordering statistic is corrupted by estimation noise alone. In a cell-free network the corruption is instead a spatial field: the co-pilot users that contaminate the two estimations are themselves randomly placed, and the same interferer degrades every serving AP of the cluster at once.

Another line of work treats pilot contamination as a source of SINR degradation. In co-located massive MIMO, \cite{Bjornson2018} showed that the contamination-induced capacity limit follows from the choice of combiner rather than from contamination itself. With multicell Minimum Mean Square Error (MMSE) combining and spatial correlation, the capacity grows with the number of antennas. The interplay between spatial correlation, pilot contamination, and multicell processing was further investigated in \cite{Sanguinetti2020}. For NOMA under training-based CSI, the impact of shared pilots on the data rate was analyzed in \cite{Cheng2018}. Moreover, pilot contamination has also been considered in network design through user pairing \cite{Dang2023} and AP selection \cite{Ghiasi2023}, while joint resource allocation for cell-free NOMA has been studied in \cite{Ye2024noma}.

\IEEEpubidadjcol
Since APs and users are randomly deployed at high densities, stochastic geometry has become a popular framework for network-level performance analysis \cite{Ngo2024ultradense}. For cell-free massive MIMO, coverage and rate have been characterized under Poisson deployments \cite{Papazafeiropoulos2020}, finite fronthaul capacity \cite{Parida2023}, dynamic AP association \cite{Guo2025}, and aerial users \cite{Qin2024aerial}. For a single served user, \cite{Lam2026} derived the uplink coverage probability under joint pilot contamination and spatial antenna correlation, using a two-point Laplace functional of the co-pilot field and a Gaussian copula to capture the dependence between the desired-gain geometric factor and the coherent interference. These analyses assume orthogonal access, so their SINR expressions omit both power-domain superposition and the SIC chain. The meta distribution of the signal-to-interference ratio \cite{Haenggi2016meta} characterizes link reliability and has been applied to large-scale NOMA networks in \cite{Salehi2019}.  These NOMA models fix the SIC ordering from the large-scale geometry, so the ordering statistic carries no estimation error \cite{Ding2014,Salehi2019}. 

Although the aforementioned studies provide important insights into stochastic-geometry-based analyses of cell-free massive MIMO and NOMA, three related issues arise when the two systems are considered jointly. First, to the best of our knowledge, the probability that the SIC order is inverted has been characterized analytically only for a single receiver \cite{Gao2017,Gao2018}, where estimation noise is the sole impairment; its behavior under a spatially random co-pilot field, and in particular under AP densification, is unknown. Second, the cell-free NOMA analyses in \cite{LiBaduge2018,Rezaei2020,Bashar2020} do not capture clustered coherent reception, pilot reuse, and power-domain SIC within a stochastic-geometry framework. Third, the effect of the NOMA power ratio on ordering reliability and user coverage has not been quantified in this setting.

This paper develops a contamination-conditional stochastic-geometry framework for uplink NOMA in a user-centric cell-free massive MIMO network. Each link statistic is conditioned on the co-pilot shot noise observed by the corresponding user. This common conditioning variable couples the channel estimates of the two paired users and captures the ambiguity in their decoding order. The main contributions are as follows.
\begin{itemize}
	\item We derive a semi-closed-form approximation for the probability that the nominal SIC order is inverted under pilot contamination in a cell-free cluster (Theorem~\ref{thm:perr}). The conditional inversion probability is given by the regularized incomplete Beta function for a single AP, and by a common-shock form through the regularized incomplete Gamma function for multiple APs. This probability decreases with the AP density toward a floor set by the positions of the co-pilot users, which does not arise in the single-receiver models of \cite{Gao2017,Gao2018}.
	
	\item We derive the coverage probability of both users under order-adaptive and order-oblivious SIC (Theorem~\ref{thm:coverage}). Each coverage probability is a Poisson mixture of quadratures over a link state that collects the geometric sources of variability. Evaluating the ordering event and the branch SINR events on this common state preserves their correlation and captures the selection gain of order-adaptive decoding.
	
	\item We derive the SINR meta distribution and the moments of the conditional success probability directly from the link state, without reconstructing the distribution from its moments (Theorem~\ref{thm:meta}).
\end{itemize}

The remainder of the paper is organized as follows. Section~\ref{sec:system} presents the system model. Section~\ref{sec:gamma} develops the contamination-conditional Gamma characterization of the composite gains and analyzes the ordering ambiguity. Section~\ref{sec:sinr} derives the branch SINRs, and Section~\ref{sec:coverage} presents the coverage and meta-distribution results. Section~\ref{sec:numerical} validates the analysis, and Section~\ref{sec:conclusion} concludes. Proofs are relegated to the appendices.

Throughout, boldface lowercase letters denote vectors and points of $\R^2$, and boldface uppercase letters denote matrices. The superscripts $(\cdot)^{\rm T}$ and $(\cdot)^{\rm H}$ denote the transpose and the conjugate transpose, $\|\cdot\|$ the Euclidean norm, $|\cdot|$ the cardinality of a set, and $\tr(\cdot)$ the trace. $\E[\cdot]$ and $\mathrm{var}(\cdot)$ denote the expectation and the variance, $\Prob(\cdot)$ the probability, and $\mathcal{L}_X$ the Laplace transform of $X$. $\CN(\mathbf{0},\mathbf{C})$ denotes the circularly symmetric complex Gaussian distribution with covariance $\mathbf{C}$, $\Gam(\kappa,\theta)$ the Gamma distribution with shape $\kappa$ and scale $\theta$, and $\cB(0,R)$ the disk of radius $R$ centered at the origin.
\section{System Model}
\label{sec:system}

We consider the uplink of a user-centric NOMA cell-free network within the service area of $\R^2$. In this network scenario, $N$-antenna APs and single-antenna users are modeled as two independent processes. Specifically, the APs are distributed as a homogeneous Poisson point process (PPP) $\Phi_a$ of density $\lambda_a$, whereas the active users form another homogeneous PPP $\Phi_u$ of density $\lambda_u$, independent of $\Phi_a$. Users are paired for NOMA transmission. Within each pair, they are indexed by $k\in\{1,2\}$, where $u_1$ denotes the user with the higher transmission power, which the CPU decodes first under the nominal order. To isolate the mechanism of pilot-induced ordering ambiguity, we consider a configuration in which the large-scale channels do not distinguish the two users. The two users of the typical pair are co-located at the origin. Thus, their large-scale channels are statistically identical, and any decoding-order inversion is caused by small-scale fading and pilot contamination rather than by the large-scale geometry. This configuration is not a pairing strategy: practical NOMA pairing favors users with distinct large-scale channels, whose received powers are separated by the geometry rather than by the power ratio alone. The co-located pair is instead the case in which $\vartheta_d$ alone sets the nominal order, so it isolates the effect of pilot contamination on the ordering statistic.

In the user-centric cell-free architecture, each user is jointly served by the APs within a cooperation radius of $R_c$ from its location, called the serving cluster. Since the typical pair is placed at the origin, its users share the same serving cluster
\begin{equation}
	\cC_0 \triangleq \Phi_a \cap \cB(0, R_c),
	\qquad M_0 \triangleq |\cC_0|.
	\label{eq:cluster}
\end{equation}
By PPP properties, the number of APs in the cluster, $M_0$, is a Poisson random variable with mean $\bar M \triangleq \pi\lambda_a R_c^2$. Given $M_0 = m$, the AP locations are i.i.d.\ uniformly distributed on $\cB(0, R_c)$. Decoding and ordering are only defined when the cluster is nonempty, so all results below condition on $M_0\geq 1$ and are weighted by the truncated Poisson mass
\begin{equation}
	p_m \triangleq \frac{\bar M^m e^{-\bar M}}{m!\,\big(1-e^{-\bar M}\big)},\qquad m\geq 1 .
	\label{eq:poissonw}
\end{equation}

With the reference power $\rho>0$, the data power ratio $\vartheta_d\in(0,1]$ and the pilot power ratio $\vartheta_p\in(0,1]$, the power-domain separation required by NOMA is created by
\begin{equation}
	\rho^d_1=\rho,\quad \rho^d_2=\vartheta_d\rho,\qquad \rho^p_1=\rho,\quad \rho^p_2=\vartheta_p\rho .
	\label{eq:powers}
\end{equation}
Under $\vartheta_p=\vartheta_d$ the weak user is penalized twice, through its data power and through the quality of its own estimate. Throughout, every pair in the network takes equal data and pilot power ratios, i.e., $\vartheta_p=\vartheta_d=\vartheta$.

\subsection{Channel Model, Pilots, and Estimation}
\label{subsec:channel}

Since the unbounded pathloss model diverges at short range, we adopt the bounded model, in which the pathloss over a distance $r$ is
\begin{equation}
	L(r) = \frac{1}{1 + r^\alpha}, \qquad \alpha > 2,
	\label{eq:pathloss}
\end{equation}
The channel $\vh_{l,u}$ from user $u$ to AP $l$ is Rayleigh fading with spatial correlation at the AP array,
\begin{equation}
	\vh_{l,u} \sim \CN\big(\mathbf{0},\; L(r_{l,u})\, \mR\big),
	\label{eq:channel}
\end{equation}
where $r_{l,u}$ is the distance between AP $l$ and user $u$, and $\mR \in \mathbb{C}^{N \times N}$ is a Hermitian positive semi-definite spatial correlation matrix common to all AP-user links.

Let $N_1 \triangleq \tr(\mR)$ and $N_2 \triangleq \tr(\mR^2)$. The channel norm then has $\E[\|\vh_{l,u}\|^2] = L(r_{l,u})\, N_1$ and $\mathrm{var}(\|\vh_{l,u}\|^2) = L^2(r_{l,u})\, N_2$, so the ratio
\begin{equation}
	\eta_R \triangleq \frac{N_2}{N_1}
	\label{eq:etaR}
\end{equation}
measures the loss of effective degrees of freedom due to correlation. It grows from $\eta_R=1$ for uncorrelated antennas to $N$ as $\mR$ approaches rank one.

The uplink pilot phase uses $\tau_p$ mutually orthogonal sequences with effective noise variance $\tau_n$. The typical pair draws a pair of distinct pilots $(\phi_1, \phi_2)$ uniformly at random from $\{1, \dots, \tau_p\}$ and assigns $\phi_k$ to user $u_k$. The set of users that share the pilot of user $k$ of the typical pair is
\begin{equation}
	\cP^\star_k \triangleq \big\{ u \in \Phi_u \setminus \{u_1, u_2\} : \phi_u = \phi_k \big\}.
	\label{eq:copilot}
\end{equation}
By independent thinning of $\Phi_u$, $\cP^\star_k$ is a homogeneous PPP of density $\lambda_u / \tau_p$. Moreover, since $\phi_1 \neq \phi_2$, $\cP^\star_1$ and $\cP^\star_2$ are two independent PPPs. The two paired users thus train on orthogonal pilots, so the contamination of their estimates originates entirely from the users outside the pair.

The pilot at AP $l$ for user $k$ of the typical pair is
\begin{equation}
	\vz_{l,k}
	= \sqrt{\rho^p_k}\, \vh_{l,k}
	+ \sum_{u \in \cP^\star_k} \sqrt{\rho^p_u}\, \vh_{l,u}
	+ \vn^p_l,
	\label{eq:pilotobs}
\end{equation}
where $\vn^p_l \sim \CN(\mathbf{0}, \tau_n \mI_N)$. Applying the MMSE estimator, the estimated channel $\vhh_{l,k}$ is obtained by
\begin{equation}
	\vhh_{l,k} \sim \CN\!\left(\mathbf{0},\; \frac{\rho^p_k L^2(r_l)}{\zeta_{l,k}}\, \mR\right),
	\label{eq:mmse}
\end{equation}
where $r_l\triangleq\|\mathbf{x}_l\|$ is the distance from AP $l$ to the typical pair, common to both users by co-location. Equation \eqref{eq:mmse} is exact for $\mR=\mI_N$; for a general $\mR$ it is the standard scalar approximation of the MMSE covariance, obtained by replacing $\big[(\rho^p_kL(r_l)+Z_k)\mR+\tau_n\mI_N\big]^{-1}$ with $\zeta_{l,k}^{-1}\mI_N$, where $Z_k$ is the co-pilot term defined in \eqref{eq:Zdef}. The pilot-aware normalization is
\begin{equation}
	\zeta_{l,k} \triangleq \rho^p_k L(r_l) + \sum_{u \in \cP^\star_k} \rho^p_u L(r_{l,u}) + \tau_n.
	\label{eq:zeta}
\end{equation}

\subsection{Uplink NOMA Signal Model and SIC at the CPU}
\label{subsec:signal}

During the data phase, the signal received at AP $l \in \cC_0$ is
\begin{equation}
	\vy_l = \sqrt{\rho^d_1}\, \vh_{l,1} s_1 + \sqrt{\rho^d_2}\, \vh_{l,2} s_2 + \sum_{u \in \Phi_u^{\mathrm{o}}} \sqrt{\rho^d_u}\, \vh_{l,u}\, s_u + \vn_l,
	\label{eq:rxsignal}
\end{equation}
where $s_k$ is the unit-power data symbol of user $k$, $\vn_l \sim \CN(\mathbf{0}, \sigma_n^2 \mI_N)$ is thermal noise, and $\Phi_u^{\mathrm{o}} \triangleq \Phi_u \setminus \{u_1, u_2\}$ denotes the set of out-of-pair users. Each user takes the role of $u_1$ or $u_2$ within its own pair with equal probability. Since the members of any interfering pair are at independent locations, we neglect the residual intra-pair dependence of their marks and model the out-of-pair transmit powers as i.i.d.\ marks with
\begin{equation}
	(\rho^d_u,\rho^p_u) = \begin{cases} (\rho,\rho) & \text{w.p. } \tfrac12,\\ (\vartheta_d\rho,\vartheta_p\rho) & \text{w.p. } \tfrac12, \end{cases}
	\qquad u \in \Phi_u^{\mathrm{o}},
	\label{eq:powermark}
\end{equation}
and denote by $\varrho\triangleq(\varrho^d,\varrho^p)$ the generic mark.
Stacking the AP-level channels across the cluster into $\vh_{\cC_0,k} \triangleq [\vh_{l_1,k}^{\rm T}, \ldots, \vh_{l_{M_0},k}^{\rm T}]^{\rm T} \in \mathbb{C}^{N M_0}$, and similarly $\vhh_{\cC_0,k}$ and $\vy_{\cC_0}$, the CPU combines the cluster observation by maximum ratio combining (MRC) with the estimated channel,
\begin{equation}
	\hat s_k \triangleq \vhh^{\rm H}_{\cC_0,k}\, \vy_{\cC_0}.
\label{eq:combiner}
\end{equation}
Since MRC is separable, $\hat s_k=\sum_{l\in\cC_0}\vhh_{l,k}^{\rm H}\vy_l$, each AP computes its term locally and the CPU only sums scalars, which keeps the fronthaul load and the complexity scalable in the user-centric architecture. Under MRC, the coherent co-pilot term sets an SINR ceiling (Section~\ref{subsec:branches}), which combining schemes that exploit spatial correlation, such as multicell MMSE combining, can mitigate \cite{Bjornson2018}. The SINR ceilings reported here are therefore specific to MRC, whereas the ordering statistic \eqref{eq:Ghat} depends only on the channel estimates and not on the combiner.
The scalar $\hat s_k$ is the decision statistic for the SIC chain of Section~\ref{sec:sinr}, whose desired-signal coefficient is the composite estimated-channel gain
\begin{equation}
	G_k \triangleq \|\vhh_{\cC_0,k}\|^2 = \sum_{l \in \cC_0} \|\vhh_{l,k}\|^2.
	\label{eq:Gk}
\end{equation}

The CPU decodes $u_1$ while treating $u_2$ as noise, subtracts the reconstructed signal of $u_1$, and then decodes $u_2$. The reconstruction uses a data-aided estimate of $\vh_{\cC_0,1}$ formed from the decoded symbols of $u_1$ over the data phase. Since the symbols of the other users are independent of those of $u_1$, this estimate is not affected by pilot contamination, and its error decreases with the length of the data phase. We model the power left after cancellation as a fraction $\epsilon\in[0,1)$ of the power of the cancelled user. The CPU orders the two users by the estimate norm averaged over a window of $n_o$ coherence blocks,
\begin{equation}
	\hat G_k \triangleq \frac{1}{n_o}\sum_{b=1}^{n_o} G_k^{(b)},
	\label{eq:Ghat}
\end{equation}
with the serving geometry fixed across the window. This requires the large-scale geometry to remain unchanged over $n_o$ coherence blocks, which holds for pedestrian and low-speed vehicular users; at higher mobility, the window must be shortened, which increases the fading contribution to the ordering statistic through \eqref{eq:Xihard}. The nominal order agrees with the ordering decision of the CPU only on the event
\begin{equation}
	\cA \triangleq \{\rho^d_1 \hat G_1 \geq \rho^d_2\, \hat G_2\} = \{\hat G_1 \geq \vartheta_d \hat G_2\}.
	\label{eq:orderevent}
\end{equation}
On the complementary event $\bar\cA$, the CPU may either keep the nominal order or decode $u_2$ first, corresponding to \emph{order-oblivious} SIC and \emph{order-adaptive} SIC, respectively. The event $\bar\cA$ is an inversion of the nominal order rather than a decoding error: on $\bar\cA$, the estimated received power of $u_2$ exceeds that of $u_1$, which may reflect either the actual channels or the estimation errors. For $\vartheta_d=\vartheta_p=1$, the two users are symmetric and both orders are equally likely. Whether an inversion helps or hurts decoding depends on whether the CPU acts on it, which is the difference between the two SIC modes.

\section{Contamination-Conditional Gain Statistics and SIC Ordering Ambiguity}
\label{sec:gamma}

The composite gain $G_k$ in \eqref{eq:Gk} is a sum of a Poisson number of correlated Gaussian quadratic forms with no exact closed form, but it is approximated by a moment-matched Gamma law in the single-user case \cite{Lam2026}. The NOMA pair requires two modifications. First, the co-pilot power marks take the two levels $\rho$ and $\vartheta\rho$, which reshapes the contamination statistics. Second, the Gamma parameters are conditioned on the contamination level itself, since its cluster-common component sustains the order-inversion floor derived below.

Let
\begin{equation}
	Z_k \triangleq \sum_{i\in\cP^\star_k}\rho^p_i L(\|\mathbf{x}_i\|)
	\label{eq:Zdef}
\end{equation}
denote the co-pilot shot noise seen by user $k$ at the origin, so that the normalization $\zeta_{l,k}$ of \eqref{eq:zeta} for an AP at distance $r$ from the origin is written as $\zeta_k = \rho^p_k L(r) + \tau_n + Z_k$, and $Z_1\perp Z_2$. The pilot-aware pathloss moments of user $k$ are given by 
\begin{align}
	\mpc{j}{k} \triangleq \frac{2}{R_c^2}\int_0^{R_c}\!\! g_j(r;\rho^p_k)\, \E\big[\zeta_k^{-n_j}\big|L(r)\big]\, r\,\mathrm{d}r,  
	\label{eq:mupc}
\end{align}
where $j\in\{1,2,3\},$ $g_1=\rho^p_k L^2$, $g_2=(\rho^p_k)^2 L^4$, $g_3=\rho^p_k L^3$, and the reciprocal orders are $n_1=n_3=1$, $n_2=2$.  The reciprocal moments in \eqref{eq:mupc} are presented through the integral of Laplace form
\begin{equation*}
	\E\big[\zeta_{k}^{-n}\,\big|\,L(r)\big]
	= \frac{1}{(n-1)!}\int_0^\infty t^{n-1}\,e^{-t(\rho^p_k L(r)+\tau_n)}\,\mathcal{L}_{Z}(t)\,\mathrm{d}t,
\end{equation*}
where $\mathcal{L}_Z$ follows from the probability generating functional (PGFL) of the co-pilot PPP,
\begin{equation}
	\mathcal{L}_{Z}(t) = \exp\!\Big(\!-\frac{2\pi\lambda_u}{\tau_p}\int_0^{\infty}\!\big(1-\E_\varrho\big[e^{-t\varrho^p L(r)}\big]\big)\, r\,\mathrm{d}r\Big).
	\label{eq:LZ}
\end{equation}

Since each co-pilot user trains with power $\rho$ or $\vartheta_p\rho$ equiprobably, $$\E_\varrho[e^{-t\varrho^p L(r)}]=\tfrac12 e^{-t\rho L(r)}+\tfrac12 e^{-t\vartheta_p\rho L(r)}.$$
The mean composite gain is $\E[G_k\,|\,M_0=m]=N_1 m\,\mpc{1}{k}$. Conditioned on $Z_k$ of \eqref{eq:Zdef}, the normalization $\zeta_k=\rho^p_k L(r)+\tau_n+Z_k$ becomes a deterministic function of the distance $r$. Given $Z_k$, each term $\|\vhh_{l,k}\|^2$ in $G_k$ depends only on the AP distance $r_l$ and its own fading. These terms are therefore i.i.d.\ across the cluster under the common-$Z$ conditioning. Under this conditioning, the conditional pilot-aware moments and their variance combination are
\begin{align}
	\mu_{j,k}(Z_k) &\triangleq \frac{2}{R_c^2}\int_0^{R_c} \frac{g_j(r;\rho^p_k)}{(\rho^p_k L(r)+Z_k+\tau_n)^{n_j}}\, r\,\mathrm{d}r,
	\label{eq:condmom}\\
	\Xi_k(Z_k) &\triangleq (N_2+N_1^2)\,\mu_{2,k}(Z_k)-N_1^2\,\mu_{1,k}^2(Z_k),
	\label{eq:condXi}
\end{align}

Conditioning every AP of the cluster on the same value $Z_k$ treats the contamination as fully correlated across the cluster, so the variance of the cluster aggregate $\sum_l \mu_{1,k}(Z_{k,l})$ scales as $m^2$. In reality, the AP at location $a$ sees the field $Z_{k}(a)=\sum_{i\in\cP^\star_k}\rho^p_i L(\|x_i-a\|)$, which decorrelates with the AP separation. By Campbell's theorem, the correlation between two APs at distance $d$ is $C(d)/C(0)$, with the kernel autocorrelation $C(d) \triangleq \int_{\mathbb{R}^2} L(\|u\|)\,L(\|u-\mathbf{d}\|)\,\mathrm{d}u$ for any $\mathbf{d}\in\R^2$ with $\|\mathbf{d}\|=d$. Averaging over the distance of two independent uniform points in $\cB(0,R_c)$ gives the mean cross-AP correlation
\begin{equation}
	\psi \triangleq \frac{\E_d[C(d)]}{C(0)},
	\label{eq:psidef}
\end{equation}
where $d$ has density $f_d(d)=(2d/R_c^2)(2/\pi)\big(\cos^{-1}\delta-\delta\sqrt{1-\delta^2}\big)$ with $\delta=d/(2R_c)$ and $0\le d\le 2R_c$. Treating the correlation of $\mu_{1,k}(\cdot)$ between two APs as that of the underlying contamination field, the variance of the cluster-aggregate conditional mean splits as
\begin{align}
	\mathrm{var}\Big(\sum_{l=1}^{m}\mu_{1,k}(Z_{k,l})\Big)&= \big[m^2\psi + m(1-\psi)\big]\, \sigma^2_{\mu,k}, \\
	\sigma^2_{\mu,k} &\triangleq \mathrm{var}\big(\mu_{1,k}(Z_k)\big),
	\label{eq:varsplit}
\end{align}
Both components are preserved by shrinking the $Z$-profile of the conditional mean by $\sqrt{\psi}$ around its average and moving the idiosyncratic remainder into the per-AP variance:
\begin{align}
	\tilde\mu_{1,k}(Z_k) &\triangleq \bar\mu_{1,k} + \sqrt{\psi}\,\big(\mu_{1,k}(Z_k)-\bar\mu_{1,k}\big),
	\label{eq:mushrink}\\
	\tilde\Xi_k(Z_k) &\triangleq \Xi_k(Z_k) + (1-\psi)\,N_1^2\, \sigma^2_{\mu,k},
	\label{eq:Xishrink}
\end{align}
where $\bar\mu_{1,k}\triangleq\E[\mu_{1,k}(Z_k)]$. Moment matching with the corrected moments \eqref{eq:mushrink}--\eqref{eq:Xishrink} yields the conditional per-block law
\begin{subequations}
	\begin{align}
		G_k \,\big|\, (m,Z_k) &\sim \Gam\big(\kg{k}(m,Z_k),\, \thg{k}(Z_k)\big),\\
		\kg{k}(m,Z_k) &= \frac{N_1^2 m\,\tilde\mu_{1,k}^2(Z_k)}{\tilde\Xi_k(Z_k)},\\
		\thg{k}(Z_k) &= \frac{\tilde\Xi_k(Z_k)}{N_1\tilde\mu_{1,k}(Z_k)}.
		\label{eq:condgammaZ}
	\end{align}
\end{subequations}

The window averaging in \eqref{eq:Ghat} compresses the fading contribution $N_2\mu_{2,k}$ to $\tilde\Xi_k$ by $1/n_o$ and leaves the geometry-induced part untouched. The ordering statistic $\hat G_k\,|\,(m,Z_k)$ therefore follows \eqref{eq:condgammaZ} evaluated at
\begin{equation}
	\tilde\Xi^{o}_k(Z_k) \triangleq \tilde\Xi_k(Z_k) - N_2\,\mu_{2,k}(Z_k)\Big(1-\frac{1}{n_o}\Big).
	\label{eq:Xihard}
\end{equation}

\begin{theorem}[Order-Inversion Probability]
\label{thm:perr}
Within the contamination-conditional Gamma model \eqref{eq:condgammaZ}, let $q_k(r;Z_k) \triangleq \rho^p_k L^2(r)/\big(\rho^p_k L(r)+Z_k+\tau_n\big)$ denote the per-AP conditional-mean kernel at serving distance $r$, so that $\mu_{1,k}(Z_k)=\E_r[q_k(r;Z_k)]$, and let
\begin{align}
	c_{12}(Z_1,Z_2) \triangleq N_1^2\Big( &\E_r\big[q_1(r;Z_1)\,q_2(r;Z_2)\big] \nonumber\\ &\qquad- \mu_{1,1}(Z_1)\,\mu_{1,2}(Z_2) \Big)
	\label{eq:cpos}
\end{align}
be the shared-position covariance kernel, with $\E_r$ taken over the serving distance ($f_r(r)=2r/R_c^2$). The probability that the nominal SIC order is inverted is approximated by
\begin{equation}
	P_{\mathrm{inv}}(\vartheta)
	= \sum_{m=1}^{\infty} p_m\; \E_{Z_1,Z_2}\big[\, \Pi_m(\vartheta; Z_1,Z_2) \,\big],
	\label{eq:perr}
\end{equation}
where the conditional inversion probability $\Pi_m$ takes a single-AP form for $m=1$,
\begin{align}
	\Pi_1 &= \E_r\Big[ I_{x_r}\big(\bar\kappa_o,\bar\kappa_o\big) \Big],\\
	x_r &\triangleq \frac{\vartheta\, q_2(r;Z_2)}{q_1(r;Z_1)+\vartheta\, q_2(r;Z_2)},\\
	\bar\kappa_o& \triangleq \frac{n_o N_1^2}{N_2},
	\label{eq:perr-m1}
\end{align}
and, for $m\geq 2$, a common-shock form matching the cross-gain covariance $\mathrm{Cov}(\hat G_1,\hat G_2\,|\,m,Z_1,Z_2)=m\,c_{12}(Z_1,Z_2)$: with the shock shape
\begin{equation}
	\chi_0 \triangleq \frac{m\,c_{12}(Z_1,Z_2)}{\thg{1}(Z_1)\,\thg{2}(Z_2)},
	\qquad 0\le\chi_0\le\min\big(\kg{1},\kg{2}\big),
	\label{eq:shockshape}
\end{equation}
and independent $W_0\sim\Gam(\chi_0,1)$, $W_k\sim\Gam(\kg{k}-\chi_0,1)$,
\begin{equation}
	\Pi_m = \E_{W_0,W_2}\bigg[ \mathrm{P}\Big(\kg{1}-\chi_0,\;
	\frac{\big[\vartheta\thg{2}(W_0+W_2)-\thg{1}W_0\big]^{+}}{\thg{1}}\Big) \bigg],
	\label{eq:perr-shock}
\end{equation}
where $\mathrm{P}(a,x)\triangleq 1-\Gamma(a,x)/\Gamma(a)$ is the regularized lower incomplete Gamma function, $I_x(a,b)$ is the regularized incomplete Beta function, and $\kg{k}=\kg{k}(m,Z_k)$, $\thg{k}=\thg{k}(Z_k)$ carry the ordering-statistic variance \eqref{eq:Xihard}. For $c_{12}=0$, \eqref{eq:perr-shock} reduces to the independent-gain form treated in Appendix~\ref{app:perr}.
\end{theorem}

\begin{IEEEproof}
	See Appendix~\ref{app:perr}.
\end{IEEEproof}
Since $q_1$ and $q_2$ both decrease with $r$, they are positively associated and $c_{12}\geq0$, so the lower bound in \eqref{eq:shockshape} holds automatically. The upper bound may become active, in which case $\chi_0$ is clipped to $\min(\kg{1},\kg{2})$.

As the AP density grows, the order-inversion probability tends to a limit. Given $(Z_1,Z_2)$, the two ordering statistics aggregate $m$ i.i.d.\ per-AP terms, so $\hat G_k/m$ converges almost surely to $N_1\tilde\mu_{1,k}(Z_k)$ as $m\to\infty$. The conditional inversion probability therefore converges to the indicator of $\{\vartheta\tilde\mu_{1,2}(Z_2)>\tilde\mu_{1,1}(Z_1)\}$, whatever the value of the shock shape $\chi_0$, which yields the \emph{order-inversion floor}
\begin{equation}
	P_{\mathrm{inv}}^{\infty}(\vartheta) \triangleq \lim_{\bar M\to\infty} P_{\mathrm{inv}}(\vartheta)
	= \Prob\big(\vartheta\,\tilde\mu_{1,2}(Z_2) > \tilde\mu_{1,1}(Z_1)\big).
	\label{eq:perrfloor}
\end{equation}
Since $\mu_{1,1}(Z_1)\to0$ as $Z_1\to\infty$ while $\mu_{1,2}(Z_2)$ remains bounded, the floor evaluated with the unshrunk profiles $\mu_{1,k}$ is positive for every $\vartheta>0$. The shrunk profiles \eqref{eq:mushrink} reproduce the variance of the cluster-averaged limit but truncate its support, so \eqref{eq:perrfloor} vanishes below the ratio $\vartheta^\star$ that solves
\begin{equation}
	\vartheta\Big[\bar\mu_{1,2}\big(1-\sqrt{\psi}\big)+\sqrt{\psi}\,\mu_{1,2}(0)\Big] = \bar\mu_{1,1}\big(1-\sqrt{\psi}\big).
	\label{eq:vtstar}
\end{equation}
Since the pilot power of user~2 is $\vartheta_p\rho$, the left-hand side depends on $\vartheta$ through $\bar\mu_{1,2}$ and $\mu_{1,2}(0)$ as well, and $\vartheta^\star$ is obtained numerically. The floor depends on the network load only through the co-pilot density $\lambda_u/\tau_p$, which governs the laws of $Z_1$ and $Z_2$. 

\section{SINR Decomposition Under SIC}
\label{sec:sinr}

\subsection{Interference Building Blocks}
\label{subsec:blocks}

Under the weighted estimate-norm approximation introduced in \eqref{eq:cohmean}, the conditional variance of every cross term at the combiner scales with $G_k$, with a coefficient depending on the interferer position. An interferer at distance $r$ contributes through two mechanisms. The coherent one is present only if it shares the pilot of user $k$: its channel is then correlated with $\vhh_{l,k}$, and the regression of one onto the other produces a nonzero mean. The incoherent one is present for every interferer, through the variance of its cross term. Averaging both over the AP position $\mathbf{x}_l\sim\mathrm{Unif}(\cB(0,R_c))$ yields three distance kernels. The coherent mechanism is captured by
\begin{equation}
	\tilde Q_k(r) \triangleq \frac{1}{\mpc{1}{k}}\, \E_{\mathbf{x}_l}\Big[ L(\|\mathbf{x}-\mathbf{x}_l\|)\, L(\|\mathbf{x}_l\|)\,\E[\zeta_k^{-1}|L(\|\mathbf{x}_l\|)] \Big],
\label{eq:Qkernel}
\end{equation}
where $\|\mathbf{x}\|=r$. The incoherent mechanism is captured by the first- and second-order kernels
\begin{align}
	\tilde L_k(r) &\triangleq \frac{1}{\mpc{1}{k}}\, \E_{\mathbf{x}_l}\Big[ L(\|\mathbf{x}-\mathbf{x}_l\|)\, \rho^p_k \nonumber\\
	&\qquad\qquad\qquad L^2(\|\mathbf{x}_l\|)\,\E[\zeta_k^{-1}|L(\|\mathbf{x}_l\|)] \Big],
	\label{eq:Lkernel}\\
	\tilde L^{(2)}_k(r) &\triangleq \frac{1}{\mpc{1}{k}}\, \E_{\mathbf{x}_l}\Big[ L^2(\|\mathbf{x}-\mathbf{x}_l\|)\, \rho^p_k \nonumber\\
	&\qquad\qquad\qquad L^2(\|\mathbf{x}_l\|)\,\E[\zeta_k^{-2}|L(\|\mathbf{x}_l\|)] \Big],
	\label{eq:L2kernel}
\end{align}
where $\tilde L^{(2)}_k$ removes the part of the incoherent variance already accounted for by the coherent component.

Summed over the co-pilot process, the coherent contributions define the pilot-contamination functional
\begin{equation}
	J_{\mathrm{pc},k} \triangleq \sum_{i\in\cP^\star_k} \rho^d_i\rho^p_i\, \tilde Q_k^2(\|\mathbf{x}_i\|).
\label{eq:Jpc}
\end{equation}

The remaining cross terms are incoherent. After the coherent part is removed, the conditional variance of the co-pilot data term is $\rho^d_i L(r_{l,i}) - \rho^d_i\rho^p_i L^2(r_{l,i})/\zeta_{l,k}$ per antenna. Averaging over the AP positions through the kernels \eqref{eq:Lkernel}--\eqref{eq:L2kernel}, the incoherent field is
\begin{align}
	I_{\mathrm{inc},k} &\triangleq \sum_{i\in\Phi_u^{\mathrm{o}}} V_{k,i},
	\label{eq:Iinc}\\
	V_{k,i} &\approx
	\begin{cases}
		\rho^d_i\,\tilde L_k(\|x_i\|) - \rho^d_i\rho^p_i\,\tilde L^{(2)}_k(\|x_i\|), & i\in\cP^\star_k,\\[2pt]
		\rho^d_i\,\tilde L_k(\|x_i\|), & i\notin\cP^\star_k .
	\end{cases}
	\label{eq:Vki}
\end{align}

Two further reductions express the denominator through the link state of Section~\ref{sec:coverage}. The first reduction concerns the incoherent field. Every incoherent and self-interference contribution scales linearly with $G_k$, with a coefficient whose mean follows from Campbell's theorem over the interferer field:
\begin{align}
	\bar I_{\mathrm{inc},k} &\triangleq \E[I_{\mathrm{inc},k}]\nonumber\\
	&= \frac{2\pi\lambda_u}{\tau_p}\!\int_0^\infty\!\E_\varrho[V_k(r;\varrho)]\,r\,\mathrm{d}r\nonumber\\
	&+ 2\pi\lambda_u\Big(1-\frac{1}{\tau_p}\Big)\!\int_0^\infty\!\E_\varrho[\varrho^d\tilde L_k(r)]\,r\,\mathrm{d}r,
	\label{eq:Iincmean}
\end{align}
where $V_k(r;\varrho)=\varrho^d\tilde L_k(r)-\varrho^d\varrho^p\tilde L^{(2)}_k(r)$, and the two integrals collect the co-pilot and non-co-pilot users, respectively. Since each co-pilot set $\cP^\star_k$ is a part of the interferer field, the fluctuation of the incoherent field is coupled to the co-pilot contaminations. We represent the field by its best linear predictor given the two co-pilot shot noises plus a remainder,
\begin{equation}
	I_{\mathrm{inc},k} \approx a_k Z_k + \bar a_k Z_{\bar k} + R_k,
	\label{eq:Iincreg}
\end{equation}
where $\bar k$ denotes the other user of the pair, $a_k\triangleq\mathrm{Cov}(I_{\mathrm{inc},k},Z_k)/\mathrm{var}(Z)$ and $\bar a_k\triangleq\mathrm{Cov}(I_{\mathrm{inc},k},Z_{\bar k})/\mathrm{var}(Z)$ follow from Campbell's theorem for two shot noises of the same co-pilot process,
\begin{align}
	\mathrm{Cov}(I_{\mathrm{inc},k},Z_k) &= \frac{2\pi\lambda_u}{\tau_p}\int_0^\infty \E_\varrho\big[\varrho^p\, V_k(r;\varrho)\big] L(r)\, r\,\mathrm{d}r,\nonumber\\
	\mathrm{Cov}(I_{\mathrm{inc},k},Z_{\bar k}) &= \frac{2\pi\lambda_u}{\tau_p}\int_0^\infty \E_\varrho\big[\varrho^d\varrho^p\big]\tilde L_k(r)\, L(r)\, r\,\mathrm{d}r,\nonumber\\
	\mathrm{var}(Z) &= \frac{2\pi\lambda_u}{\tau_p}\int_0^\infty \E_\varrho\big[(\varrho^p)^2\big] L^2(r)\, r\,\mathrm{d}r,
	\label{eq:Iinccov}
\end{align}
and the remainder $R_k$ is modeled by a Gamma variable matched to its mean $\bar I_{\mathrm{inc},k}-(a_k+\bar a_k)\E[Z]$ and to its variance $\mathrm{var}(I_{\mathrm{inc},k})-(a_k^2+\bar a_k^2)\mathrm{var}(Z)$. The variance of the field follows from Campbell's theorem as
\begin{align}
	\mathrm{var}&(I_{\mathrm{inc},k}) = \frac{2\pi\lambda_u}{\tau_p}\int_0^\infty \E_\varrho\E_{\cC_0}\big[V_k^2(r;\varrho)\big]\, r\,\mathrm{d}r \nonumber\\
	&+ 2\pi\lambda_u\Big(1-\frac{1}{\tau_p}\Big)\int_0^\infty \E_\varrho\big[(\varrho^d)^2\big]\,\E_{\cC_0}\big[\tilde L_k^2(r)\big]\, r\,\mathrm{d}r,
	\label{eq:Iincvar}
\end{align}
where the kernels are squared for a given serving-cluster configuration before being averaged over $\cC_0$ and over the angle of the interferer position. The two remainders are coupled comonotonically, $R_k=F^{-1}_{R_k}(U_B)$ with a common uniform variable $U_B$, because the two incoherent fields are formed by the same interferers. The self-interference coefficient is $\bar\Delta_{\mathrm{self},k}\triangleq (\mpc{3}{k}-\mpc{2}{k})/\mpc{1}{k}$. The conditional variances involve the quadratic form $\vhh^{\mathrm{H}}\mR\vhh$, which we replace by $\eta_R\|\vhh\|^2$ with $\eta_R$ of \eqref{eq:etaR}; the substitution is exact for $\mR=\mI$ and matches the mean for a general $\mR$, since $\E[\vhh^{\mathrm{H}}\mR\vhh]/\E[\|\vhh\|^2]=N_2/N_1$.

The second reduction concerns the coherent sum. Conditioned on the estimate, the coherent contribution of each co-pilot user is proportional to $G_k^2$. Its coefficient is the squared estimate-weighted counterpart of \eqref{eq:Qkernel}. We keep this product form with the coefficient $\rho^p_k$ and move the randomness of the alignment into the law of $J_{\mathrm{pc},k}$, as detailed in Section~\ref{subsec:laplace}. The pilot power appears because the regression coefficient in \eqref{eq:regression} is normalized by the training amplitude of the served user. The residual block-to-block fluctuation of the alignment is averaged inside the coverage tail of Section~\ref{sec:coverage}.

The remaining interference source is the other user of the typical pair. Since the paired users are co-located and use orthogonal pilots, this interference enters through the incoherent cross term at zero distance. Setting $\mathbf{x}=\mathbf{0}$ in \eqref{eq:Lkernel} reduces the integrand to $\rho^p_k L^3(\|x_l\|)\,\E[\zeta_k^{-1}]$, which is the integrand of $\mpc{3}{k}$. This defines the intra-pair leakage coefficient
\begin{equation}
	\bar\Delta_{\mathrm{pair},k} \triangleq \tilde L_k(0) = \frac{\mpc{3}{k}}{\mpc{1}{k}}.
	\label{eq:nu}
\end{equation}

\subsection{Branch SINRs}
\label{subsec:branches}

We derive the effective SINR of $u_1$ on the nominal branch, the remaining branches following by the same steps. Substituting the received signal \eqref{eq:rxsignal} into the combiner output $\hat s_1=\vhh^{\mathrm{H}}_{\cC_0,1}\vy_{\cC_0}$ and grouping the contributions,
\begin{align}
	\hat s_1 &= \underbrace{\sqrt{\rho}\,\vhh^{\mathrm{H}}_{\cC_0,1}\vh_{\cC_0,1}}_{\text{desired}+\text{self-interference}}\,s_1
	+ \underbrace{\sqrt{\vartheta\rho}\,\vhh^{\mathrm{H}}_{\cC_0,1}\vh_{\cC_0,2}}_{\text{intra-pair}}\,s_2 \nonumber\\
	&\quad + \underbrace{\sum_{i\in\cP^\star_1}\sqrt{\rho^d_i}\,\vhh^{\mathrm{H}}_{\cC_0,1}\vh_{\cC_0,i}\,s_i}_{\text{co-pilot (coherent+incoherent)}}
	+ \underbrace{\sum_{i\in\Phi_u^{\mathrm{o}}\setminus\cP^\star_1}\sqrt{\rho^d_i}\,\vhh^{\mathrm{H}}_{\cC_0,1}\vh_{\cC_0,i}\,s_i}_{\text{non-co-pilot (incoherent)}}\nonumber\\
	& \quad+ \vhh^{\mathrm{H}}_{\cC_0,1}\vn_{\cC_0} .
	\label{eq:z1decomp}
\end{align}
Conditioned on the estimate $\vhh_{\cC_0,1}$, the effective SINR is the ratio of the squared conditional mean of the desired term to the sum of the conditional second moments of the remaining terms. 

Decomposing the channel as $\vh_{\cC_0,1}=\vhh_{\cC_0,1}+\vht_{\cC_0,1}$ and using the orthogonality of the MMSE estimate, the desired term has conditional mean $\sqrt{\rho}\,\|\vhh_{\cC_0,1}\|^2=\sqrt{\rho}\,G_1$, so the numerator of the SINR is $\rho\,G_1^2$.

For the co-pilot contribution, joint Gaussianity of $(\vh_{l,i},\vhh_{l,1})$ for $i\in\cP^\star_1$ gives the coherent regression
\begin{equation}
	\E\big[\vh_{l,i}\,\big|\,\vhh_{l,1}\big]
= \frac{\sqrt{\rho^p_i}\,L(r_{l,i})}{\sqrt{\rho^p_1}\,L(r_l)}\,\vhh_{l,1}.
	\label{eq:regression}
\end{equation}
Summing \eqref{eq:regression} over the cluster and applying the weighted estimate-norm approximation $\|\vhh_{l,1}\|^2\approx G_1 w_l$ with $w_l = \rho L^2(r_l)/\big(\zeta_{l,1}\, m\, \mpc{1}{1}\big)$,
\begin{align}
	\E & \big[\sqrt{\rho^d_i}\,\vhh^{\mathrm{H}}_{\cC_0,1}\vh_{\cC_0,i}\,\big|\,\vhh_{\cC_0,1}\big]\nonumber\\
&  \qquad \qquad = \frac{\sqrt{\rho^d_i\rho^p_i}}{\sqrt{\rho^p_1}}\sum_{l\in\cC_0}\frac{L(r_{l,i})}{L(r_l)}\,\|\vhh_{l,1}\|^2 \nonumber\\
&  \qquad \qquad \approx \sqrt{\rho^d_i\rho^p_i}\,\sqrt{\rho^p_1}\;G_1\,\frac{1}{m\,\mpc{1}{1}}\sum_{l\in\cC_0}\frac{L(r_{l,i})\,L(r_l)}{\zeta_{l,1}} \nonumber\\
&  \qquad \qquad \approx \sqrt{\rho^d_i\rho^p_i}\,\sqrt{\rho^p_1}\;G_1\,\tilde Q_1(\|x_i\|),
	\label{eq:cohmean}
\end{align}
where the last step replaces the cluster sum by the kernel average \eqref{eq:Qkernel}. The co-pilot means add in power, so this mechanism contributes $\rho^p_1\,G_1^2\sum_{i\in\cP^\star_1}\rho^d_i\rho^p_i\tilde Q_1^2(\|x_i\|)=\rho^p_1\,G_1^2\,J_{\mathrm{pc},1}$ by \eqref{eq:Jpc}.

The remaining terms have zero conditional mean and, by Section~\ref{subsec:blocks}, conditional variances
\begin{align}
	\text{self-interference:}&\quad \rho\,\eta_R\,\bar\Delta_{\mathrm{self},1}\,G_1,\nonumber\\
	\text{intra-pair leakage:}&\quad \vartheta\rho\,\eta_R\,\bar\Delta_{\mathrm{pair},1}\,G_1,\nonumber\\
	\text{incoherent field and noise:}&\quad \big(\eta_R\,I_{\mathrm{inc},1}+\sigma_n^2\big)\,G_1,
	\label{eq:condvars}
\end{align}
by \eqref{eq:nu} and \eqref{eq:Iinc}, each linear in $G_1$ whereas the coherent contribution is quadratic.

Dividing the numerator $\rho G_1^2$ and the sum of \eqref{eq:condvars} by $G_1$ and representing $I_{\mathrm{inc},1}$ by \eqref{eq:Iincreg}, the four branch SINRs of the SIC chain share a single form,
\begin{equation}
	\mathrm{SINR}_k^{(\nu)} = \frac{\rho^d_k\, G_k}{\rho^p_k J_{\mathrm{pc},k}\, G_k + \beta_k^{(\nu)}},
	\qquad \nu\in\{\cA,\bar\cA\},
	\label{eq:sinrgen}
\end{equation}
with the branch offset
\begin{equation}
	\beta_k^{(\nu)} \triangleq \rho^d_k\,\eta_R\bar\Delta_{\mathrm{self},k} + \bar\rho_k^{(\nu)}\,\eta_R\bar\Delta_{\mathrm{pair},k} + \eta_R I_{\mathrm{inc},k} + \sigma_n^2,
	\label{eq:betagen}
\end{equation}
where $\bar\rho_k^{(\nu)}$ is the intra-pair interference power seen by user $k$ on branch $\nu$: the full transmit power of its partner while the partner still awaits decoding, and the residual left by imperfect cancellation once it is decoded,
\begin{equation}
	\bar\rho_1^{(\cA)}=\vartheta\rho,\quad
	\bar\rho_2^{(\cA)}=\epsilon\rho,\quad
	\bar\rho_2^{(\bar\cA)}=\rho,\quad
	\bar\rho_1^{(\bar\cA)}=\epsilon\vartheta\rho .
	\label{eq:pipow}
\end{equation}

The coherent term $\rho^p_k J_{\mathrm{pc},k} G_k$ is the only denominator component that grows with $G_k$, so as $G_k\to\infty$ the SINR saturates at $(\rho^d_k/\rho^p_k)/J_{\mathrm{pc},k}$, which equals $1/J_{\mathrm{pc},k}$ for both users under $\vartheta_p=\vartheta_d$.

\subsection{Joint Laplace Transform of the Coherent Contaminations}
\label{subsec:laplace}

Besides the incoherent fields, which are functions of $(Z_1,Z_2,U_B)$ through \eqref{eq:Iincreg}, the random interference terms left in \eqref{eq:sinrgen}--\eqref{eq:betagen} are the coherent contaminations $J_{\mathrm{pc},1}$ and $J_{\mathrm{pc},2}$. The pair is characterized through the joint Laplace transform
\begin{equation}
	\mathcal{L}(t_1,t_2) \triangleq \E\big[e^{-t_1 J_{\mathrm{pc},1}-t_2 J_{\mathrm{pc},2}}\big].
	\label{eq:Ldef}
\end{equation}

\begin{lemma}[Joint Laplace transform]
	\label{lem:laplace}
	Under the power marking \eqref{eq:powermark}, and with the squared coherent kernel of each co-pilot user treated as an independent mark $\tilde Q_k^2(r;\varpi)$ over the serving-AP configuration seen by the user, its angle, and the fading of the combining weights, the transform \eqref{eq:Ldef} factorizes as
	\begin{align}
		&\mathcal{L}(t_1,t_2)\nonumber\\
		&= \prod_{k=1}^{2}\exp\!\Bigg\{\!-\frac{2\pi\lambda_u}{\tau_p}\!\int_0^\infty\!\! \Big(1-\E_{\varrho,\varpi}\big[e^{-t_k\varrho^d\varrho^p\tilde Q_k^2(r;\varpi)}\big]\Big)\, r\,\mathrm{d}r \Bigg\},
		\label{eq:pairlaplace}
	\end{align}
	where $\E_{\varrho,\varpi}[\cdot]$ averages over the two equiprobable mark pairs of \eqref{eq:powermark} and over the alignment mark $\varpi$. In particular, $J_{\mathrm{pc},1}$ and $J_{\mathrm{pc},2}$ are mutually independent.
\end{lemma}
\begin{IEEEproof}
	Under the independent-mark model, $J_{\mathrm{pc},k}$ in \eqref{eq:Jpc} is a shot noise of the marked PPP $\cP^\star_k$ with marks $(\varrho^d,\varrho^p,\varpi)$. Since $\phi_1\neq\phi_2$, the sets $\cP^\star_1$ and $\cP^\star_2$ are independent thinnings of $\Phi_u$, so the expectation in \eqref{eq:Ldef} factorizes over $k$, which is the statement $J_{\mathrm{pc},1}\perp J_{\mathrm{pc},2}$. Applying the PGFL of a marked PPP of density $\lambda_u/\tau_p$ to each factor gives \eqref{eq:pairlaplace}.
\end{IEEEproof}

The kernel $\tilde Q^2_k(r;\varpi)$ is a ratio of two correlated random sums over the cluster. We therefore sample the cluster configuration and evaluate the mark average in \eqref{eq:pairlaplace} over the quantile nodes of the sampled law.

The coverage analysis of Section~\ref{sec:coverage} requires the cumulative distribution function (CDF) of each coherent contamination.. We recover $F_{J^{\mathrm{s}}_{k}}$ from the marginal transforms $\mathcal{L}(t,0)$ and $\mathcal{L}(0,t)$ by the Euler inversion of $\mathcal{L}(t)/t$ \cite{AbateWhitt2006}. The same inversion applied to $\mathcal{L}_{Z}$ of \eqref{eq:LZ} gives the contamination CDF $F_{Z_k}$.

The independent-mark model of \eqref{eq:pairlaplace} treats the marks of the interferers as independent, whereas the serving-cluster configuration is common to all of them within a realization. We restore this common component multiplicatively as $J_{\mathrm{pc},k}=\Omega_k J^{\mathrm{s}}_k$, where $J^{\mathrm{s}}_k$ has the CDF obtained above and $\Omega_k\sim\Gam\big(c_{M,k}^{-2},c_{M,k}^{2}\big)$ is independent of $J^{\mathrm{s}}_k$. The shape parameter follows from $c_{M,k}$, the coefficient of variation of the conditional mean $\E[J_{\mathrm{pc},k}\,|\,\cC_0]$ over the cluster configurations.

\section{Coverage Probability and Meta Distribution}
\label{sec:coverage}

\subsection{Threshold Algebra and Order-Aware Events}

Let $T_1$ and $T_2$ denote the target SINR thresholds of the two users. The SINR \eqref{eq:sinrgen} increases with $G_k$, so the threshold event of user~1 on the nominal branch reduces to a condition on the gain,
\begin{align}
	\{\mathrm{SINR}_1^{(\cA)}>T_1\}& = \big\{\big(\rho - T_1\rho^p_1 J_{\mathrm{pc},1}\big) G_1 > T_1\,\beta_1^{(\cA)}\big\} \nonumber\\
	&= \{G_1 > \gamma_1^{(\cA)}\},
	\label{eq:thr1}
\end{align}
with the conditional gain threshold
\begin{equation}
	\gamma_1^{(\cA)} \triangleq \frac{T_1\,\beta_1^{(\cA)}}{\rho - T_1\,\rho^p_1 J_{\mathrm{pc},1}},
	\qquad J_{\mathrm{pc},1} < \frac{\rho}{T_1\rho^p_1}.
	\label{eq:x1}
\end{equation}

The coefficient of $G_1$ is positive only under the feasibility condition in \eqref{eq:x1}. Otherwise, the SINR ceiling of Section~\ref{subsec:branches} lies below $T_1$, the event becomes impossible, and $\gamma_1^{(\cA)}=\infty$. The three remaining thresholds follow from \eqref{eq:sinrgen} with the branch powers of \eqref{eq:pipow}.

Let $\cE_k$ denote the coverage event of user $k$ under order-adaptive SIC. Since on each branch the second-decoded user is covered only if the first stage succeeds, the events take the chain form
\begin{align}
	\cE_1 &= \big(\cA \cap \{\mathrm{SINR}_1^{(\cA)}>T_1\}\big) \nonumber\\
	&\quad\cup \big(\bar\cA \cap \{\mathrm{SINR}_2^{(\bar\cA)}>T_2\} \cap \{\mathrm{SINR}_1^{(\bar\cA)}>T_1\}\big),
	\label{eq:E1}\\
	\cE_2 &= \big(\cA \cap \{\mathrm{SINR}_1^{(\cA)}>T_1\} \cap \{\mathrm{SINR}_2^{(\cA)}>T_2\}\big) \nonumber\\
	&\quad\cup \big(\bar\cA \cap \{\mathrm{SINR}_2^{(\bar\cA)}>T_2\}\big).
	\label{eq:E2}
\end{align}
The ordering statistic \eqref{eq:Ghat} is computed over a window distinct from the data block, so the ordering event and the branch SINR events share the geometry of the realization while drawing independent fading. We therefore condition all quantities on a link state that retains the geometric sources of variability and average the fading inside. The order remains random given that state, so the two branches coexist within one link state.

The link state is $\mathcal{S}\triangleq(M_0,Z_1,Z_2,Y_1,Y_2,U_B)$, where $Y_k$ is the geometric factor of the gain of user $k$ defined below and $U_B$ is the common uniform variable of the incoherent remainders in \eqref{eq:Iincreg}. The contaminations $Z_1\perp Z_2$ are represented by a quadrature $\{(z_i,w_i)\}_{i=1}^{n_z}$ of $F_{Z_k}$ with nodes at Gauss--Legendre points $u_i$ in probability space, $F_{Z_k}(z_i)=u_i$; the same placement is used for $Y_k$ and $U_B$.

For each user $k$, $Z_k$ and $J_{\mathrm{pc},k}$ are shot-noise functionals of the \emph{same} co-pilot process, with kernels $\varrho^p L$ and $\varrho^d\varrho^p\tilde Q_k^2$, and are therefore strongly positively dependent. We couple them comonotonically,
\begin{equation}
	J_{\mathrm{pc},k}(z) \triangleq F^{-1}_{J_{\mathrm{pc},k}}\big(F_{Z_k}(z)\big),
	\label{eq:comonotone}
\end{equation}
with $F_{J_{\mathrm{pc},k}}$ the CDF of $\Omega_kJ^{\mathrm{s}}_k$ from Section~\ref{subsec:laplace}.

Given $(m,z_k)$, the composite gain splits into a fading part, of per-AP variance $N_2\mu_{2,k}(z_k)$ as in \eqref{eq:Xihard}, and a geometric part due to the AP positions and to the idiosyncratic contamination of each AP. Here the contamination correlation between two serving APs is weighted by the sensitivity of the estimate norm to the contamination, since the APs close to the pair dominate $G_k$,
\begin{align}
	\psi_{w,k} &\triangleq \frac{\E_{\mathbf{x},\mathbf{x}'}\big[w_k(\mathbf{x})\,w_k(\mathbf{x}')\,C(\|\mathbf{x}-\mathbf{x}'\|)\big]}{C(0)\,\E_{\mathbf{x}}[w_k(\mathbf{x})]^2},\nonumber\\
w_k(\mathbf{x}) &\triangleq \frac{\rho^p_k L^2(\|\mathbf{x}\|)}{\big(\rho^p_k L(\|\mathbf{x}\|)+\E[Z_k]+\tau_n\big)^2},
\label{eq:psiw}
\end{align}
with $\mathbf{x},\mathbf{x}'$ independent and uniform on $\cB(0,R_c)$. The uniform average $\psi$ of \eqref{eq:psidef} is retained in Theorem~\ref{thm:perr}, where the ordering statistic of each user enters only through the comparison \eqref{eq:orderevent} and no tail probability of $G_k$ is evaluated. Repeating \eqref{eq:mushrink}--\eqref{eq:Xishrink} with $\psi_{w,k}$ in place of $\psi$ gives $\tilde\mu^{w}_{1,k}$ and $\tilde\Xi^{w}_k$, and the conditional gain law used for coverage is
\begin{subequations}
	\begin{align}
		G_k\,\big|\,(m,z_k,y_k) &\sim \Gam\big(m\kappa_{f,k}(z_k),\,\theta_{f,k}(z_k)\,y_k\big),\\
		Y_k\,\big|\,(m,z_k) &\sim \Gam\big(m\kappa_{p,k}(z_k),\,(m\kappa_{p,k}(z_k))^{-1}\big),\\
		\kappa_{f,k} &= \frac{N_1^2(\tilde\mu^{w}_{1,k})^2}{c_{f,k}N_2\mu_{2,k}},\quad \theta_{f,k} = \frac{c_{f,k}N_2\mu_{2,k}}{N_1\tilde\mu^{w}_{1,k}},\\
		\kappa_{p,k} &= \frac{N_1^2(\tilde\mu^{w}_{1,k})^2}{\tilde\Xi^{w}_k-N_2\mu_{2,k}},
		\label{eq:gainsplit}
	\end{align}
\end{subequations}
where the unit-mean factor $Y_k$ carries the geometric part, all moments are evaluated at $z_k$, and $c_{f,k}$ is the Jensen correction of the fading shape, obtained by averaging $1/\kappa_{f,k}$ over the realized cluster configurations. The two geometric factors share the serving APs. A Gaussian copula couples them, with correlation given by the shared-position covariance \eqref{eq:cpos} normalized by the geometric variances,
\begin{equation}
	c_Y \triangleq \frac{\E\big[c_{12}(Z_1,Z_2)/(\tilde\mu^{w}_{1,1}\tilde\mu^{w}_{1,2})\big]}{\sqrt{\prod_{k=1}^{2}\E\big[(\tilde\Xi^{w}_k-N_2\mu_{2,k})/(\tilde\mu^{w}_{1,k})^2\big]}},
	\label{eq:rhoY}
\end{equation}
The joint weights of the nodes of $(Y_1,Y_2)$ follow by integrating the copula over the corresponding cells of the probability space.

The $n_o$ blocks of the window share the geometric factor $y_k$, so averaging them multiplies the shape by $n_o$ and divides the scale by $n_o$, which gives $\hat G_k\,|\,\mathcal{S}\sim\Gam\big(n_o m\kappa_{f,k},\ \theta_{f,k}\,y_k/n_o\big)$. The two ordering statistics are conditionally independent. By the Beta reduction of Appendix~\ref{app:perr}, the conditional inversion probability is
\begin{align}
	\Pi(\mathcal{S}) &= I_{x_\Pi}\big(n_o m\kappa_{f,1},\ n_o m\kappa_{f,2}\big),\nonumber\\
	x_\Pi &\triangleq \frac{\vartheta\,\theta_{f,2}\,y_2}{\theta_{f,1}\,y_1+\vartheta\,\theta_{f,2}\,y_2}.
	\label{eq:Pistate}
\end{align}

The inversion probability \eqref{eq:Pistate} and the order-inversion probability \eqref{eq:perr} of Theorem~\ref{thm:perr} describe the same event through two representations of the cross-gain dependence: a common shock in \eqref{eq:perr-shock}, and the copula of $(Y_1,Y_2)$ here.

With the representation \eqref{eq:Iincreg}, the branch offsets $\beta_k^{(\nu)}$ of \eqref{eq:betagen} become deterministic functions of $(z_1,z_2,u_B)$, and repeating the threshold derivation \eqref{eq:thr1}--\eqref{eq:x1} on each branch with the coupled contamination \eqref{eq:comonotone} gives
\begin{equation}
	\gamma_k^{(\nu)}(\mathcal{S},\mathcal{J}) = \frac{T_k\,\beta_k^{(\nu)}(\mathcal{S})}{\rho^d_k - T_k\,\rho^p_k\,\mathcal{J}\,J_{\mathrm{pc},k}(z_k)},
	\qquad \nu\in\{\cA,\bar\cA\},
	\label{eq:xbranchZ}
\end{equation}
where $\gamma_k^{(\nu)}=\infty$ once the denominator reaches zero. The unit-mean jitter $\mathcal{J}\sim\Gam(v_{J,k}^{-1},v_{J,k})$ carries the block-to-block fluctuation of the coherent alignment, $v_{J,k}$ being the relative variance of $J_{\mathrm{pc},k}$ over the fading and interferer angles at a fixed cluster configuration. The conditional branch tail is
\begin{equation}
	S_k^{(\nu)}(\mathcal{S}) \triangleq \E_{\mathcal{J}}\Big[1-\mathrm{P}\Big(m\kappa_{f,k}(z_k),\,\frac{\gamma_k^{(\nu)}(\mathcal{S},\mathcal{J})}{\theta_{f,k}(z_k)\,y_k}\Big)\Big].
	\label{eq:Skg}
\end{equation}

\begin{theorem}[Coverage under pilot-contaminated ordering]
\label{thm:coverage}
With the notation \eqref{eq:Pistate}--\eqref{eq:Skg}, define the branch success probabilities
\begin{align}
	& A_1 \triangleq S_1^{(\cA)},\qquad \bar A_1 \triangleq S_2^{(\bar\cA)}S_1^{(\bar\cA)},\nonumber\\
	& A_2 \triangleq S_1^{(\cA)}S_2^{(\cA)},\qquad \bar A_2 \triangleq S_2^{(\bar\cA)}.
	\label{eq:branchsucc}
\end{align}
Within the conditional model of Section~\ref{sec:gamma} and the interference reductions of Section~\ref{subsec:blocks}, the coverage probabilities under order-adaptive SIC are approximated by
\begin{equation}
	P_{c,k} = \sum_{m=1}^{\infty} p_m\; \E_{\mathcal{S}\,|\,m}\Big[\big(1-\Pi(\mathcal{S})\big)A_k(\mathcal{S}) + \Pi(\mathcal{S})\,\bar A_k(\mathcal{S})\Big],
	\label{eq:covadapt}
\end{equation}
for $k\in\{1,2\}$, where the expectation is taken with the quadrature of $(Z_1,Z_2)$, the copula weights of $(Y_1,Y_2)$, and the nodes of $U_B$. Under order-oblivious SIC,
\begin{align}
	P^{\mathrm{ob}}_{c,1} &= \sum_{m=1}^{\infty} p_m\; \E_{\mathcal{S}\,|\,m}\big[S_1^{(\cA)}(\mathcal{S})\big],
	\label{eq:covobliv1}\\
	P^{\mathrm{ob}}_{c,2} &= \sum_{m=1}^{\infty} p_m\; \E_{\mathcal{S}\,|\,m}\big[S_1^{(\cA)}(\mathcal{S})\,S_2^{(\cA)}(\mathcal{S})\big].
	\label{eq:covobliv2}
\end{align}
\end{theorem}
\begin{IEEEproof}
	See Appendix~\ref{app:coverage}.
\end{IEEEproof}

In \eqref{eq:covadapt}, both $\Pi$ and the branch tails depend on the common state $(z_k,y_k)$, which retains the  correlation between the ordering event and the branch SINR events. A mixture weighted by the unconditional $P_{\mathrm{inv}}$ would discard this correlation.

\subsection{Meta Distribution of the SINR}
\label{subsec:meta}

Being a spatial average, $P_{c,k}(T)$ conceals the reliability disparity across links, which the meta distribution of the SINR characterizes instead \cite{Haenggi2016meta}.

Let $O\in\{\cA,\bar\cA\}$ denote the ordering decision taken by the CPU on the observation window, which is a property of the link and is held for all its data blocks. Define the conditional success probability of user $k$ given the link state and that decision, $P_{s,k}(T\,|\,\mathcal{S},O) \triangleq \Prob(\cE_k \,|\, \mathcal{S}, O)$, which approximates the conditional success probability given the realization of the point processes, and the meta distribution
\begin{equation}
	\bar F_{P_{s,k}}(T,x) \triangleq \Prob\big( P_{s,k}(T\,|\,\mathcal{S},O) > x \big),\qquad x\in[0,1].
	\label{eq:metadef}
\end{equation}
Denote by $M_{n,k}(T) \triangleq \E\big[P_{s,k}(T\,|\,\mathcal{S},O)^n\big]$ the $n$-th moment of this random variable, $n\geq 1$. By construction, $M_{1,k}(T) = P_{c,k}(T)$.

The components of $\mathcal{S}$ are properties of the realization and are therefore held fixed in $P_{s,k}$, whereas the small-scale fading and the block-to-block fluctuation of the coherent alignment are averaged out through \eqref{eq:Skg}. Conditioned on $\mathcal{S}$, the order is kept with probability $1-\Pi(\mathcal{S})$ and inverted with probability $\Pi(\mathcal{S})$, and the conditional success probability is that of the selected branch,
\begin{equation}
	P_{s,k}(T\,|\,\mathcal{S},O) = \begin{cases} A_k(\mathcal{S}), & \text{order kept},\\ \bar A_k(\mathcal{S}), & \text{order inverted},\end{cases}
	\label{eq:psZ}
\end{equation}
with the branch success probabilities \eqref{eq:branchsucc}.

\begin{theorem}[Meta distribution of the SINR]
\label{thm:meta}
The meta distribution of user $k$ is approximated by
\begin{align}
	&\bar F_{P_{s,k}}(T,x)= \sum_{m=1}^{\infty} p_m\; \E_{\mathcal{S}\,|\,m}
	\begin{bmatrix}
		\big(1-\Pi\big)\mathbf{1}\{A_k>x\}\\
		 + \Pi\,\mathbf{1}\{\bar A_k>x\}
	\end{bmatrix},
	\label{eq:metaBeta}
\end{align}
with $\Pi$, $A_k$ and $\bar A_k$ evaluated at $\mathcal{S}$. The moments of the conditional success probability are
\begin{equation*}
	M_{n,k}(T) = \sum_{m=1}^{\infty} p_m\; \E_{\mathcal{S}\,|\,m}\Big[\big(1-\Pi\big)A_k^n + \Pi\,\bar A_k^n\Big], \quad n\geq 1.
\end{equation*}
\end{theorem}
\begin{IEEEproof}
	Take the expectation of $\mathbf{1}\{P_{s,k}>x\}$ and of $P_{s,k}^n$ in \eqref{eq:psZ} over the selected branch and then over $\mathcal{S}$, with the law \eqref{eq:poissonw} of $M_0$.
\end{IEEEproof}

\subsection{Effective Pair Throughput}
\label{subsec:throughput}

Theorem~\ref{thm:coverage} is evaluated at a fixed threshold and ignores the pilot overhead. To capture the trade-off between estimation quality, overhead and superposition gain, we define the effective pair throughput, in bit/s/Hz, as
\begin{align}
	\mathcal{T}&(\vartheta,\tau_p,R_c) \nonumber \\
	&\qquad\triangleq \Big(1-\frac{\tau_p}{\tau_c}\Big) \sum_{k=1}^{2}\int_0^\infty \frac{P_{c,k}(T;\vartheta,\tau_p,R_c)}{(1+T)\ln 2}\,\mathrm{d}T,
	\label{eq:throughput}
\end{align}
where $\tau_c$ is the coherence block length in channel uses and,  $P_{c,k}(T)$ denotes the coverage at the common threshold $T_1=T_2=T$. The prefactor discounts the channel uses spent on training.

\section{Numerical Results and Discussion}
\label{sec:numerical}

\subsection{Simulation Setup}
\label{subsec:setup}
In this section, Monte Carlo simulations are used to verify the analytical results and to illustrate the performance trends. The main simulation parameters are summarized in Table~\ref{tab:params}.

\begin{table}[!h]
	\caption{Simulation parameters}
	\label{tab:params}
	\centering
	\begin{tabular}{lll}
		\hline
		Parameter & Symbol & Value \\
		\hline
		Normalized reference power & $\rho$ & 1\\
		Pathloss exponent & $\alpha$ & $4$ \\
		Cooperation radius & $R_c$ & $1$ \\
		AP density & $\lambda_a$ & $5$ \\
		Active user density & $\lambda_u$ & $4$ \\
		Antennas per AP & $N$ & $6$ \\
		Spatial correlation & $\mR$ & $\mI_N$ ($\eta_R=1$) \\
		Pilot length & $\tau_p$ & $8$ \\
		Coherence block & $\tau_c$ & $50$ \\
		Data power ratio & $\vartheta$ & $0.8$ \\
		Pilot power ratio & $\vartheta_p$ & $\vartheta$ \\
		Residual SIC fraction & $\epsilon$ & $0.01$ \\
		Ordering window & $n_o$ & $24$ \\
		Pilot-phase noise & $\tau_n$ & $10^{-2}$ \\
		Thermal noise & $\sigma_n^2$ & $10^{-3}$ \\
		\hline
	\end{tabular}
\end{table}

In each realization, the point processes, the pilot assignment and the power marks are fixed, and the fading is redrawn in every block. Each interfering pair uses two distinct pilots and complementary power marks, unlike the i.i.d.\ marks of \eqref{eq:powermark}. Since $\mR=\mI_N$, each $\|\vhh_{l,k}\|^2$ is drawn from its exact Gamma law. The normalization $\zeta_{l,k}$ is computed from the contamination field at AP $l$. The effective SINR is then obtained from the conditional moments of \eqref{eq:z1decomp}, evaluated over the realized serving APs and interferers. The simulation does not use the approximations of Sections~\ref{sec:gamma}-\ref{sec:coverage}. The ordering decision is made on an independent window of $n_o$ blocks and kept for all data blocks. The conditional success probability is the fraction of data blocks in which the SINR exceeds the threshold. Since orthogonal multiple access involves no SIC ordering, the comparisons below are between order-adaptive and order-oblivious SIC under the same pilot contamination. In all figures, the analysis lies within $1.4$ percentage points of the simulated probabilities and within $1.5\%$ of the simulated throughput.

\subsection{Order-Inversion Probability}
\label{subsec:num-perr}

\begin{figure}[!h]
	\centering
	\includegraphics[width=0.9\linewidth]{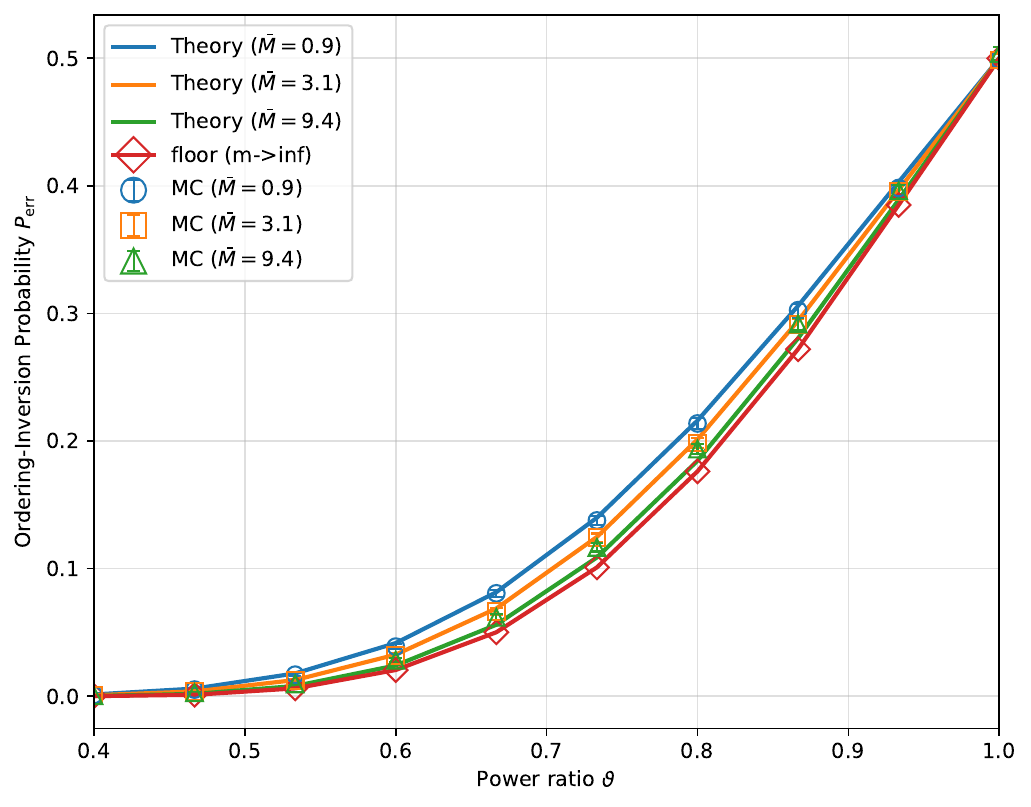}
	\caption{Order-inversion probability versus the power ratio $\vartheta$ for three mean cluster sizes $\bar M\in\{0.9,3.1,9.4\}$, i.e. $\lambda_a\in\{0.29,0.99,2.99\}$, together with the densification floor.}
	\label{fig:perr}
\end{figure}

Fig.~\ref{fig:perr} illustrates the order-inversion probability versus the power ratio $\vartheta$ for three mean cluster sizes, together with the floor \eqref{eq:perrfloor}. 

A larger cluster averages the fading over more APs. The contamination difference persists, because each co-pilot interferer degrades the estimates at all serving APs simultaneously. The order-inversion probability thus decreases with the cluster size toward a positive floor. At the baseline $\vartheta=0.8$, increasing the mean cluster size from $0.9$ to $9.4$ reduces it from $21.6\%$ to $18.5\%$.
 This value lies close to the floor of $17.6\%$. At large $\vartheta$, further densification therefore brings little gain in ordering reliability.

\subsection{Meta Distribution}
\label{subsec:num-meta}

\begin{figure}[!h]
	\centering
	\includegraphics[width=0.9\linewidth]{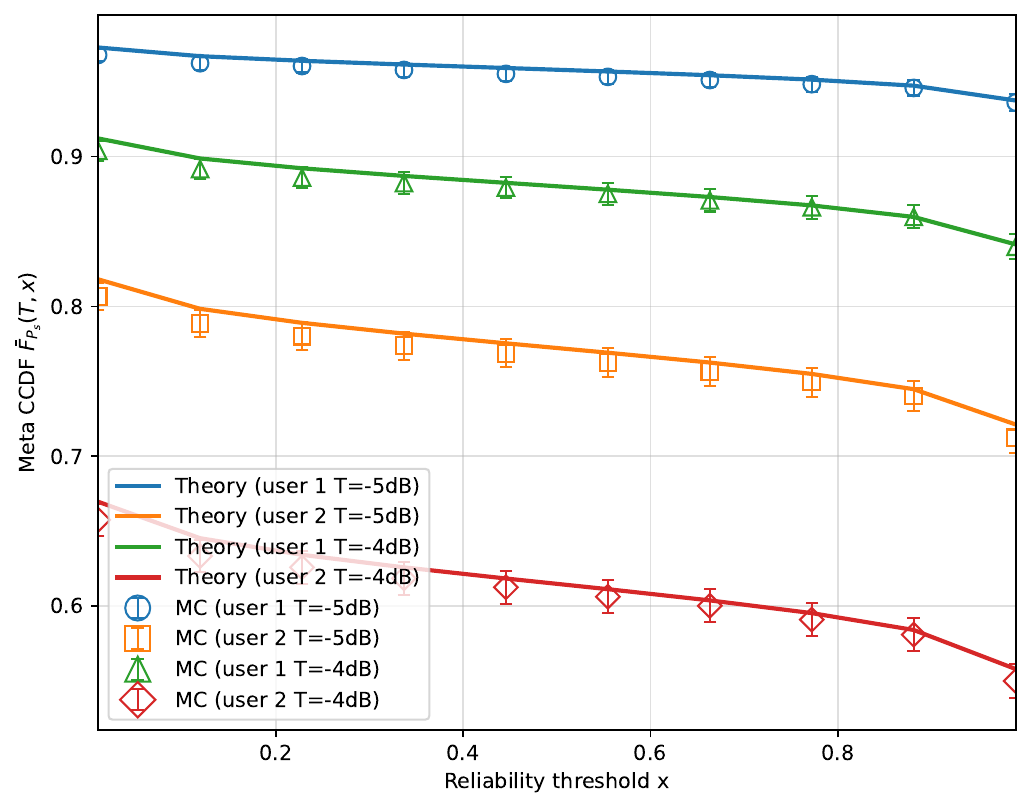}
	\caption{Meta distribution of the SINR for the two users at $T=-5$~dB and $T=-4$~dB, with the remaining parameters of Table~\ref{tab:params}.}
	\label{fig:meta}
\end{figure}

Fig.~\ref{fig:meta} illustrates the meta distribution of the SINR versus the reliability threshold $x$ for the two users at $T=-5$~dB and $T=-4$~dB. Most links fall into two classes: those that succeed in almost every block and those that almost never succeed. The coherent combining over the serving cluster averages the fading, so the SINR of each link fluctuates little across blocks, and a link whose contamination ceiling lies below the threshold fails in almost every block. At $T=-5$~dB, the conditional success probability of user~2 exceeds $0.99$ on $72.1\%$ of the links and falls below $0.01$ on $18.2\%$ of them. The corresponding fractions for user~1 are $93.7\%$ and $2.7\%$.

Raising the threshold moves links from the first class to the second. At $T=-4$~dB, the fraction of links of user~2 with a conditional success probability above $0.99$ decreases to $55.8\%$, and the fraction below $0.01$ increases to $33.0\%$.

\subsection{Order-Adaptive Versus Order-Oblivious SIC}
\label{subsec:num-adaptive}

\begin{figure}[!h]
	\centering
	\includegraphics[width=0.9\linewidth]{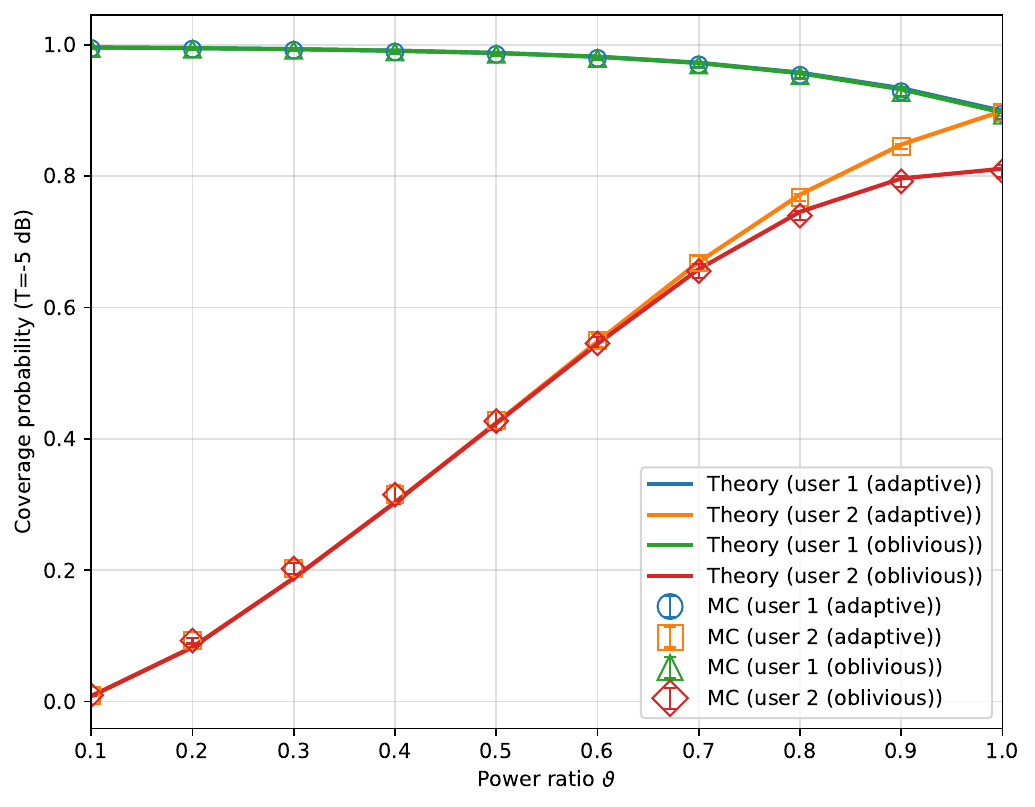}
	\caption{Coverage probability of the two users versus the power ratio $\vartheta$ at $T=-5$~dB, under order-adaptive and order-oblivious SIC, with the remaining parameters of Table~\ref{tab:params}.}
	\label{fig:adapt}
\end{figure}

Fig.~\ref{fig:adapt} illustrates the coverage probability of the two users versus $\vartheta$ at $T=-5$~dB under order-adaptive and order-oblivious SIC. Since the interference from its partner before cancellation grows with $\vartheta$, the coverage of user~1 decreases. In contrast, the data and pilot powers of user~2 increase with $\vartheta$, so its coverage grows. Under order-adaptive SIC, as $\vartheta$ increases from $0.1$ to $1$, the coverage probability of user~1 decreases by $9.7$ percentage points, from $99.6\%$ to $89.9\%$. Meanwhile, the coverage probability of user~2 increases from $0.8\%$ to $89.9\%$ over the same range of $\vartheta$.

The two modes differ only on the inverted links, so their separation follows the order-inversion probability of Fig.~\ref{fig:perr}.
 For $\vartheta\le0.4$, inversions are rare, and the two modes yield nearly identical coverage. For larger $\vartheta$, inversions become frequent, and the two modes separate. The gain of order-adaptive SIC concentrates on user~2. 
On the inverted links, user 1 is likely the weaker user. Order-oblivious SIC nevertheless decodes it first, so the first stage fails more often and each failure propagates to user 2. Order-adaptive SIC instead decodes user 2 first on these links, so its coverage depends only on its own SINR. Under order-oblivious SIC, the coverage of user~2 saturates at about $81.1\%$ as $\vartheta$ approaches one. The gain of order-adaptive SIC grows with $\vartheta$ and reaches $8.8$ percentage points at $\vartheta=1$, where the coverage of user~2 rises to $89.9\%$.

For user~1, decoding second on the inverted links has two opposite effects: its success requires the prior decoding of user~2, but its intra-pair interference reduces to the residual left after cancelling user~2's signal. The two effects nearly offset each other, so the coverage of user~1 under the two modes differs by less than $0.3$ percentage points. The additional loss of user~2 under order-oblivious SIC thus results from the fixed decoding order, and order-adaptive SIC removes it while preserving the coverage of user~1.

\subsection{Effective Throughput and the Decoding Rule}
\label{subsec:num-taup}

\begin{figure}[!h]
	\centering
	\includegraphics[width=0.9\linewidth]{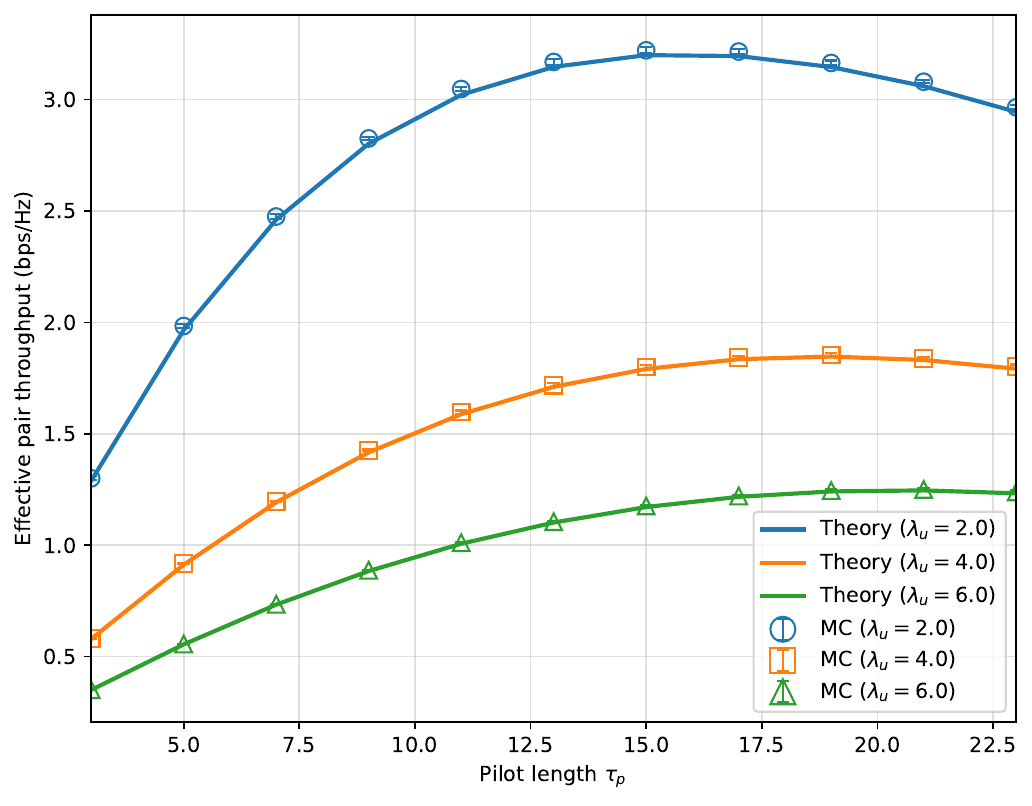}
	\caption{Effective pair throughput versus the pilot length $\tau_p$ for three user densities, with the remaining parameters of Table~\ref{tab:params}.}
	\label{fig:taup}
\end{figure}

Fig.~\ref{fig:taup} illustrates the effective pair throughput versus the pilot length $\tau_p$ for three user densities. A longer pilot reduces the density of co-pilot users. The estimates improve, and the SINR ceiling rises. This gain saturates, whereas the training overhead grows linearly with $\tau_p$. The throughput therefore peaks at an intermediate pilot length. For $\lambda_u=2$, $4$ and $6$, the optimal pilot lengths are $15$, $19$ and $21$, with peak throughputs of $3.2$, $1.8$ and $1.2$~bps/Hz.

The optimal pilot length grows more slowly than the load. A longer pilot would lower the contamination further, but its overhead would exceed the coverage gain. A heavier load is therefore served at a higher co-pilot density, and the peak throughput decreases by $61.1\%$ from $\lambda_u=2$ to $\lambda_u=6$. The area throughput $\lambda_u\mathcal{T}/2$ increases by $15.4\%$ from $\lambda_u=2$ to $\lambda_u=4$ and remains nearly constant from $\lambda_u=4$ to $\lambda_u=6$. 

Around the optimum, the coverage gain and the overhead of a longer pilot nearly balance. The throughput therefore varies little over a wide range of pilot lengths. The optimal length for the highest load remains close to optimal for lighter loads. For example, $\tau_p=21$ reduces the throughput at $\lambda_u=2$ by $4.4\%$ relative to its peak and leaves the throughput at $\lambda_u=4$ nearly unchanged. In contrast, a short pilot strongly reduces the throughput. At $\tau_p=3$, the throughput reaches $40.3\%$ of the peak for $\lambda_u=2$ and $28.1\%$ for $\lambda_u=6$.

\begin{figure}[!t]
	\centering
	\includegraphics[width=0.9\linewidth]{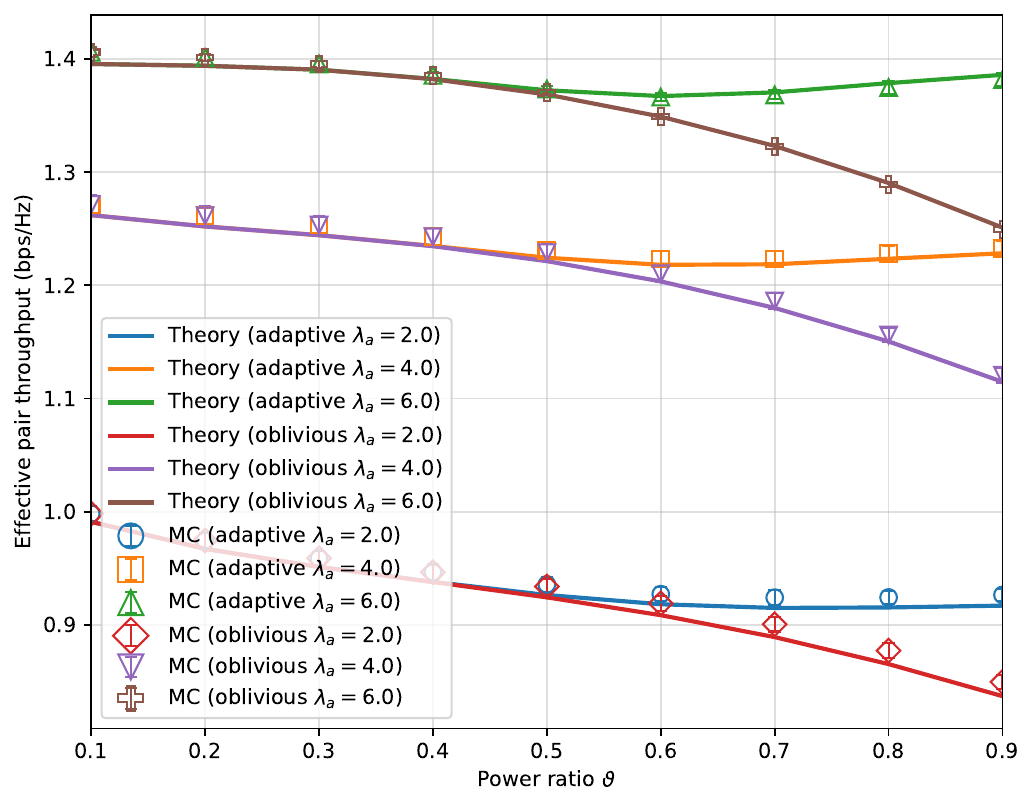}
	\caption{Effective pair throughput versus the power ratio $\vartheta$ under order-adaptive and order-oblivious SIC, for three AP densities, with the remaining parameters of Table~\ref{tab:params}.}
	\label{fig:modes}
\end{figure}

Fig.~\ref{fig:modes} illustrates the effective pair throughput versus $\vartheta$ under order-adaptive and order-oblivious SIC. As $\vartheta$ grows, the rate of user~1 decreases while that of user~2 increases. As for the coverage, the two modes coincide at small $\vartheta$. At larger $\vartheta$, the decoding rule determines the contribution of user~2. Under order-oblivious SIC, user~2 remains dependent on the decoding of user~1 on the inverted links. Its rate gain falls short of the loss of user~1, and the throughput decreases monotonically. Under order-adaptive SIC, user~2 is decoded first on these links. At high $\vartheta$, its rate gain exceeds the loss of user~1, so the throughput recovers after a shallow minimum between $\vartheta=0.6$ and $\vartheta=0.7$. For $\lambda_a=6$, the oblivious throughput at $\vartheta=0.9$ lies $10.4\%$ below its value at $\vartheta=0.1$, whereas the adaptive throughput nearly returns to that value. At $\vartheta=0.9$, order-adaptive SIC yields $9.6\%$ to $10.8\%$ more throughput than order-oblivious SIC over the three densities.

A denser cluster raises the SINR of user~2 on the links where it is decoded first. The recovery under order-adaptive SIC is therefore stronger at higher AP density. For $\lambda_a=2$, the adaptive throughput at $\vartheta=0.9$ remains $7.5\%$ below its value at $\vartheta=0.1$. The density gain diminishes: at $\vartheta=0.3$, increasing $\lambda_a$ from $2$ to $4$ raises the throughput by $30.8\%$, and from $4$ to $6$ by $11.7\%$.

\section{Conclusion}
\label{sec:conclusion}
This paper analyzed the effect of pilot reuse on the decoding order in a user-centric cell-free network that superimposes two users in the power domain. Conditioning on the co-pilot interference level yields semi-analytical approximations of the inversion probability of the nominal decoding order, the coverage probability of each user under either decoding rule, and the meta distribution of the conditional success probability. The order-inversion probability decreases with the AP density toward a floor  governed by the positions of the users that reuse the same pilot. Order-adaptive decoding raises the coverage of the weak user, which a fixed decoding order limits, while preserving the coverage of the strong user. The meta distribution further separates the links whose SINR ceiling lies below the target from those that meet it in almost every block.

\appendices

\section{Proof of Theorem~\ref{thm:perr}}
\label{app:perr}
Fix $m$ and condition on the contamination pair $(Z_1,Z_2)$. For $m\geq 2$, the shapes and scales $(\kg{k},\thg{k})$ below carry the ordering-statistic variance \eqref{eq:Xihard}. For $m=1$, since the cross-AP shrinkage underlying \eqref{eq:Xihard} does not apply to a single serving AP, the single-AP variance is window-averaged directly.

\emph{Case $m=1$.} Both users are served by the single AP at distance $r$. Given $(r,Z_1,Z_2)$, the estimate norm of user $k$ is a quadratic form in the $N$ estimated antenna coefficients, with
\begin{align}
	\E\big[G_k\,\big|\,r,Z_k\big] &= N_1\,q_k(r;Z_k),\\
	\mathrm{var}\big(G_k\,\big|\,r,Z_k\big) &= N_2\,q_k^2(r;Z_k).
	\label{eq:apx-m1mom}
\end{align}
Moment matching and averaging over the $n_o$ independent fading blocks of \eqref{eq:Ghat} give
\begin{align}
	\hat G_k \,\big|\,(r,Z_k) &\sim \Gam\Big(\bar\kappa_o,\; \frac{N_2\,q_k(r;Z_k)}{n_o N_1}\Big),\\
	\bar\kappa_o &= \frac{n_o N_1^2}{N_2},
	\label{eq:apx-m1law}
\end{align}
so the shape is common to both users and the whole dependence on $(r,Z_k)$ is carried by the scale. The matching is exact for $\mR=\mI$, where $\|\vhh_{l,k}\|^2$ is a sum of $N$ i.i.d.\ exponential terms and $\bar\kappa_o=n_oN$, and is the usual two-moment approximation otherwise. The two statistics are conditionally independent, the fading and pilot-noise realizations of the two users being independent, so the Beta reduction \eqref{eq:apx-beta} with shapes $(\bar\kappa_o,\bar\kappa_o)$ applies and the common factor $N_2/(n_o N_1)$ cancels in the threshold,
\begin{align}
	x_r = \frac{\vartheta\,\thg{2}}{\thg{1}+\vartheta\,\thg{2}}
	= \frac{\vartheta\,q_2(r;Z_2)}{q_1(r;Z_1)+\vartheta\,q_2(r;Z_2)},
	\label{eq:apx-m1x}
\end{align}
and averaging over $r$ yields $\Pi_1$ of \eqref{eq:perr-m1}. 

\emph{Case $m\geq 2$.} The gains aggregate $m$ i.i.d.\ per-AP terms evaluated at the shared positions $\{r_l\}$. Since the fading is independent across users and $Z_1\perp Z_2$, only the shared positions correlate the two gains,
\begin{align}
	&\mathrm{Cov}\big(\hat G_1,\hat G_2\,\big|\,m,Z_1,Z_2\big)\nonumber\\
	&= m\,\mathrm{Cov}\big(\|\vhh_{l,1}\|^2,\,\|\vhh_{l,2}\|^2\big)\nonumber\\
	&= m N_1^2\Big(\E_r\big[q_1(r;Z_1)\,q_2(r;Z_2)\big] - \mu_{1,1}(Z_1)\,\mu_{1,2}(Z_2)\Big)\nonumber\\
	&= m\,c_{12}(Z_1,Z_2).
	\label{eq:apx-cov}
\end{align}
The common-shock construction
\begin{align}
	\hat G_1 &= \thg{1}(W_0+W_1),\\
	\hat G_2 &= \thg{2}(W_0+W_2),\\
	\chi_0 &= \frac{m\,c_{12}}{\thg{1}\thg{2}},
	\label{eq:apx-shock}
\end{align}
with independent $W_0\sim\Gam(\chi_0,1)$ and $W_k\sim\Gam(\kg{k}-\chi_0,1)$, matches both marginals and \eqref{eq:apx-cov} by construction. The inversion event then becomes a one-sided condition on $W_1$,
\begin{align*}
\{\vartheta \hat G_2 > \hat G_1\}
= \bigg\{ W_1 < \frac{\vartheta\thg{2}(W_0+W_2)-\thg{1}W_0}{\thg{1}} \bigg\},
\end{align*}
Taking the CDF of $W_1$ conditionally on $(W_0,W_2)$ gives \eqref{eq:perr-shock}.

\emph{Independent-gain reduction.} When $c_{12}=0$, the shock disappears and \eqref{eq:condgammaZ} leaves two conditionally independent Gamma variables $G_k\sim\Gam(\kg{k},\thg{k})$ with $\kg{k}=\kg{k}(m,Z_k)$ and $\thg{k}=\thg{k}(Z_k)$. With $W_k\triangleq G_k/\thg{k}\sim\Gam(\kg{k},1)$ independent, dividing $\vartheta\thg{2}W_2>\thg{1}W_1$ by $W_1+W_2$ gives
\begin{equation}
	\{\vartheta G_2 > G_1\}=\Big\{B<\frac{\vartheta\,\thg{2}}{\thg{1}+\vartheta\,\thg{2}}\Big\},
	\qquad B\triangleq\frac{W_1}{W_1+W_2},
	\label{eq:apx-beta}
\end{equation}
Since $B\sim\mathrm{Beta}(\kg{1},\kg{2})$, its CDF gives the conditional inversion probability $I_{x}(\kg{1},\kg{2})$, with $x$ the threshold in \eqref{eq:apx-beta}. Finally, $(Z_1,Z_2)$ is independent of $M_0$, because the co-pilot processes are thinnings of $\Phi_u$, which is independent of $\Phi_a$, so the tower property gives
\begin{align}
	P_{\mathrm{inv}}(\vartheta)
	&= \E_m\Big[\E_{Z_1,Z_2}\big[ \Pi_m(\vartheta;Z_1,Z_2) \big]\;\Big|\; m\geq 1\Big]
	\nonumber\\
	&= \sum_{m=1}^{\infty} p_m\, \E_{Z_1,Z_2}\!\big[ \Pi_m(\vartheta;Z_1,Z_2)\big],
	\label{eq:apx-tower}
\end{align}
which is \eqref{eq:perr}.\hfill$\blacksquare$

\section{Proof of Theorem~\ref{thm:coverage}}
\label{app:coverage}
We prove \eqref{eq:covadapt} for $k=2$; the case $k=1$ follows by exchanging the branch success probabilities according to \eqref{eq:E1}. The order-oblivious forms follow by dropping the ordering constraint.

By the law of total probability over the cluster size, $P_{c,2}=\sum_{m\ge1} p_m\,\Prob(\cE_2\,|\,M_0=m)$ with the weight \eqref{eq:poissonw}. Fix $m$ and condition on $\mathcal{S}$. The contaminations are independent by pilot orthogonality, and $J_{\mathrm{pc},k}(Z_k)$ of \eqref{eq:comonotone} inherits this independence, being a measurable function of $Z_k$; the incoherent fields are functions of $(Z_1,Z_2,U_B)$ by \eqref{eq:Iincreg}, so every branch threshold \eqref{eq:xbranchZ} is deterministic given $(\mathcal{S},\mathcal{J})$. Since $J_{\mathrm{pc},k}(z_k)$ is fixed given $z_k$, the jitter $\mathcal{J}$ is independent of the fading, and the fading of the two users is disjoint, \eqref{eq:gainsplit} factorizes:
\begin{align}
	&(G_1, G_2)\,\big|\,\mathcal{S}\nonumber\\
	& \quad\;\sim\; \Gam\big(m\kappa_{f,1}(z_1),\theta_{f,1}(z_1)y_1\big) \nonumber\\ 
	&\qquad\qquad\otimes \Gam\big(m\kappa_{f,2}(z_2),\theta_{f,2}(z_2)y_2\big).
	\label{eq:apx-condindep}
\end{align}
Since the window fading is independent of the data block, the ordering event is conditionally independent of the branch SINR events given $\mathcal{S}$, and the order is inverted with probability $\Pi(\mathcal{S})$ of \eqref{eq:Pistate}. Using \eqref{eq:E2},
\begin{align}
	&\Prob(\cE_2\,|\,\mathcal{S})\nonumber\\
	&= \big(1-\Pi(\mathcal{S})\big)\,\Prob\big(\mathrm{SINR}_1^{(\cA)}>T_1,\; \mathrm{SINR}_2^{(\cA)}>T_2\,\big|\,\mathcal{S}\big) \nonumber\\
	&\quad + \Pi(\mathcal{S})\,\Prob\big(\mathrm{SINR}_2^{(\bar\cA)}>T_2\,\big|\,\mathcal{S}\big).
	\label{eq:apx-joint}
\end{align}
By \eqref{eq:thr1}, $\{\mathrm{SINR}_k^{(\nu)}>T_k\}=\{G_k>\gamma_k^{(\nu)}(\mathcal{S},\mathcal{J})\}$, and by \eqref{eq:apx-condindep} the two gain events on the nominal branch are conditionally independent. Averaging the jitter of each user, which is independent across users, gives
\begin{align}
	\Prob\big(\mathrm{SINR}_1^{(\cA)}>T_1,\; \mathrm{SINR}_2^{(\cA)}>T_2\,\big|\,\mathcal{S}\big) &= S_1^{(\cA)}(\mathcal{S})\,S_2^{(\cA)}(\mathcal{S}),\nonumber\\
	\Prob\big(\mathrm{SINR}_2^{(\bar\cA)}>T_2\,\big|\,\mathcal{S}\big) &= S_2^{(\bar\cA)}(\mathcal{S}),
	\label{eq:apx-1d}
\end{align}
with $S_k^{(\nu)}$ of \eqref{eq:Skg}. Substituting \eqref{eq:apx-1d} into \eqref{eq:apx-joint} gives $(1-\Pi)A_2+\Pi\bar A_2$ with \eqref{eq:branchsucc}. Taking the expectation over $\mathcal{S}$ given $m$ with the quadratures of the state variables and substituting into the total-probability expansion above yields \eqref{eq:covadapt}. Setting $\Pi\equiv0$ gives \eqref{eq:covobliv1}-\eqref{eq:covobliv2}. \hfill$\blacksquare$.

\bibliographystyle{IEEEtran}
\bibliography{refs}

\vfill

\end{document}